\pdfoutput=1
\documentclass{article}

\usepackage{PRIMEarxiv}

\usepackage[utf8]{inputenc}
\usepackage[T1]{fontenc}
\usepackage{amsmath}
\usepackage{amssymb}
\usepackage{amsthm}
\usepackage{booktabs}
\usepackage{array}
\usepackage{tabularx}
\usepackage{float}
\usepackage{placeins}
\usepackage{microtype}
\usepackage{graphicx}
\usepackage{xcolor}
\usepackage{fancyhdr}
\usepackage{xspace}
\xspaceaddexceptions{\%}
\usepackage[round]{natbib}
\usepackage{url}
\usepackage{xurl}
\usepackage{hyperref}
\hypersetup{colorlinks=true, linkcolor=blue, citecolor=blue, urlcolor=blue}
\usepackage[capitalise,nameinlink]{cleveref}
\newtheorem{proposition}{Proposition}
\hypersetup{pdftitle={Do AI Agent Teams Earn Their Keep? What Recursive Collective Intelligence Can Take Over from Human Oversight},
  pdfauthor={Zihan Chen, Di Zhu, Lei Nico Zheng},
  pdfkeywords={recursive collective intelligence, recursive self-improvement, delegation, human oversight, agentic AI, multi-agent systems, AI agents, coding agents, large language models, collective intelligence}}
\graphicspath{{figures/}}

\newcommand{\CarryCorrect}{4.3\xspace}
\newcommand{\CarryCorrectSE}{1.9\xspace}
\newcommand{\CarryFail}{\ensuremath{-}1.0\xspace}
\newcommand{\CarryFailSE}{0.8\xspace}
\newcommand{\CarryMedian}{29\xspace}
\newcommand{\CarryN}{3,614\xspace}
\newcommand{\CommonLenCapD}{70.1\xspace}
\newcommand{\CommonLenCapMarginHi}{\ensuremath{-}16.5\xspace}
\newcommand{\CommonLenCapMarginLo}{\ensuremath{-}22.4\xspace}
\newcommand{\CommonLenCapS}{89.7\xspace}
\newcommand{\CommonLenDOne}{93.1\xspace}
\newcommand{\CommonLenMargin}{\ensuremath{-}3.9\xspace}
\newcommand{\CommonLenMarginAbs}{3.9\xspace}
\newcommand{\CommonLenMarginHi}{\ensuremath{-}3.2\xspace}
\newcommand{\CommonLenMarginLo}{\ensuremath{-}4.7\xspace}
\newcommand{\CommonLenMarginSolo}{\ensuremath{-}3.6\xspace}
\newcommand{\CommonLenMarginSoloAbs}{3.6\xspace}
\newcommand{\CommonLenSTwo}{97.0\xspace}
\newcommand{\CommonLenSTwoSolo}{96.7\xspace}
\newcommand{\CommonLenSecondDeleg}{5\xspace}
\newcommand{\CommonN}{40,227\xspace}
\newcommand{\CommonNDeleg}{5,571\xspace}
\newcommand{\CommonStrCapD}{34.4\xspace}
\newcommand{\CommonStrCapS}{57.5\xspace}
\newcommand{\CommonStrDOne}{48.2\xspace}
\newcommand{\CommonStrMargin}{\ensuremath{-}16.2\xspace}
\newcommand{\CommonStrMarginHi}{\ensuremath{-}14.2\xspace}
\newcommand{\CommonStrMarginLo}{\ensuremath{-}18.0\xspace}
\newcommand{\CommonStrMarginSolo}{\ensuremath{-}14.5\xspace}
\newcommand{\CommonStrSOne}{45.8\xspace}
\newcommand{\CommonStrSTwo}{64.4\xspace}
\newcommand{\CommonStrSTwoSolo}{62.8\xspace}
\newcommand{\CommonStrSecondDeleg}{8\xspace}
\newcommand{\DataEnd}{September 2026\xspace}
\newcommand{\DataStart}{January 2026\xspace}
\newcommand{\DecisionBAbs}{1.4\xspace}
\newcommand{\DecisionBsessAbs}{1.0\xspace}
\newcommand{\DecisionBunw}{\ensuremath{-}1.5\xspace}
\newcommand{\DecisionFirstBAbs}{1.0\xspace}
\newcommand{\DecisionFirstN}{2,419\xspace}
\newcommand{\DecisionFirstSE}{0.5\xspace}
\newcommand{\DecisionN}{5,268\xspace}
\newcommand{\DecisionSE}{0.3\xspace}
\newcommand{\DecisionSEsess}{0.3\xspace}
\newcommand{\DecisionSEunw}{0.3\xspace}
\newcommand{\DecisionShareImmediate}{53\xspace}
\newcommand{\DelegAfterFailAbs}{3.4\xspace}
\newcommand{\DelegAfterFailSE}{0.7\xspace}
\newcommand{\DelegFirstEp}{29\xspace}
\newcommand{\DelegLaterEp}{11\xspace}
\newcommand{\FailFirstEp}{7.3\xspace}
\newcommand{\FailLaterEp}{9.0\xspace}
\newcommand{\FlowAll}{90,031\xspace}
\newcommand{\FlowBack}{19\xspace}
\newcommand{\FlowDev}{45,471\xspace}
\newcommand{\FlowNext}{63,137\xspace}
\newcommand{\FlowNextAny}{63,589\xspace}
\newcommand{\FlowNoLabel}{433\xspace}
\newcommand{\FlowRaw}{91,555\xspace}
\newcommand{\FlowTool}{73,395\xspace}
\newcommand{\FollowB}{\ensuremath{-}2.3\xspace}
\newcommand{\FollowBAbs}{2.3\xspace}
\newcommand{\FollowDeleg}{82.4\xspace}
\newcommand{\FollowSE}{0.9\xspace}
\newcommand{\FollowSolo}{86.8\xspace}
\newcommand{\InfoCtx}{0.87\xspace}
\newcommand{\InfoCtxSE}{0.55\xspace}
\newcommand{\InfoTools}{\ensuremath{-}0.42\xspace}
\newcommand{\InfoToolsSE}{0.28\xspace}
\newcommand{\InfoWords}{\ensuremath{-}0.36\xspace}
\newcommand{\InfoWordsSE}{0.24\xspace}
\newcommand{\InfoWordssess}{\ensuremath{-}0.18\xspace}
\newcommand{\InfoWordssessSE}{0.24\xspace}
\newcommand{\LaterAnyBAbs}{2.6\xspace}
\newcommand{\LaterAnyMean}{20.7\xspace}
\newcommand{\LaterAnyN}{36,028\xspace}
\newcommand{\LaterAnySE}{0.7\xspace}
\newcommand{\LaterCondB}{\ensuremath{-}1.3\xspace}
\newcommand{\LaterCondSE}{0.6\xspace}
\newcommand{\LeeHi}{\ensuremath{-}0.6\xspace}
\newcommand{\LeeHiRaw}{1.8\xspace}
\newcommand{\LeeLo}{\ensuremath{-}3.2\xspace}
\newcommand{\LeeLoRaw}{\ensuremath{-}3.5\xspace}
\newcommand{\LeeRaw}{\ensuremath{-}3.0\xspace}
\newcommand{\LeeTrim}{2.6\xspace}
\newcommand{\LeeTrimRaw}{5.0\xspace}
\newcommand{\MeanFailDeleg}{6.3\xspace}
\newcommand{\MeanFailSolo}{9.2\xspace}
\newcommand{\MedCtxStart}{117\xspace}
\newcommand{\MedDurDeleg}{636\xspace}
\newcommand{\MedDurSolo}{135\xspace}
\newcommand{\MedSubSeconds}{94\xspace}
\newcommand{\MedSubTokens}{59\xspace}
\newcommand{\MedSubToolUses}{19\xspace}
\newcommand{\MedToolsDeleg}{17\xspace}
\newcommand{\MedToolsSolo}{6\xspace}
\newcommand{\NArtifactEdits}{5,718\xspace}
\newcommand{\NDevelopersData}{591\xspace}
\newcommand{\NDevelopersMain}{463\xspace}
\newcommand{\NEditAgentdef}{263\xspace}
\newcommand{\NEditDoc}{7,789\xspace}
\newcommand{\NEditInstr}{1,553\xspace}
\newcommand{\NEditInstrOther}{842\xspace}
\newcommand{\NEditMemory}{3,470\xspace}
\newcommand{\NEditSkill}{432\xspace}
\newcommand{\NEpisodesAll}{90,031\xspace}
\newcommand{\NEpisodesMain}{45,471\xspace}
\newcommand{\NLeadMissing}{21\xspace}
\newcommand{\NMainDelegated}{6,040\xspace}
\newcommand{\NReplayed}{1,524\xspace}
\newcommand{\NReposData}{705\xspace}
\newcommand{\NReposMain}{513\xspace}
\newcommand{\NSessionsAll}{10,448\xspace}
\newcommand{\NSessionsData}{17,968\xspace}
\newcommand{\NSessionsMain}{5,719\xspace}
\newcommand{\NSpawnsCC}{29,773\xspace}
\newcommand{\NSpawnsFailed}{564\xspace}
\newcommand{\NSpawnsNoResult}{199\xspace}
\newcommand{\NoteAsked}{1.0\xspace}
\newcommand{\NoteAskedSE}{0.9\xspace}
\newcommand{\NoteDiff}{1.3\xspace}
\newcommand{\NoteDiffSE}{1.3\xspace}
\newcommand{\NoteNAsked}{80\xspace}
\newcommand{\NoteNSelf}{133\xspace}
\newcommand{\NoteSelf}{2.3\xspace}
\newcommand{\NoteSelfSE}{0.9\xspace}
\newcommand{\OsterDelta}{1.8\xspace}
\newcommand{\PremiumLead}{2.0\xspace}
\newcommand{\PremiumLeadLo}{1.88\xspace}
\newcommand{\PremiumSteps}{6.3\xspace}
\newcommand{\PremiumStepsLo}{5.86\xspace}
\newcommand{\PremiumTime}{4.4\xspace}
\newcommand{\PremiumTimeLo}{4.04\xspace}
\newcommand{\PremiumToklo}{2.2\xspace}
\newcommand{\PremiumTokloLo}{2.02\xspace}
\newcommand{\RecAutoFail}{0.8\xspace}
\newcommand{\RecAutoFailSE}{0.6\xspace}
\newcommand{\RecAutoFailSolo}{1.0\xspace}
\newcommand{\RecAutoFailSoloSE}{0.7\xspace}
\newcommand{\RecAutoFailTeam}{0.0\xspace}
\newcommand{\RecAutoFailTeamDiff}{\ensuremath{-}1.0\xspace}
\newcommand{\RecAutoFailTeamDiffSE}{1.2\xspace}
\newcommand{\RecAutoFailTeamSE}{1.1\xspace}
\newcommand{\RecDocFail}{0.8\xspace}
\newcommand{\RecDocFailSE}{0.8\xspace}
\newcommand{\RecInstrBoth}{137\xspace}
\newcommand{\RecInstrFail}{1.5\xspace}
\newcommand{\RecInstrFailSE}{0.7\xspace}
\newcommand{\RecInstrFailTr}{1.5\xspace}
\newcommand{\RecInstrFailTrSE}{0.7\xspace}
\newcommand{\RecInstrReads}{11.8\xspace}
\newcommand{\RecInstrReadsSE}{6.1\xspace}
\newcommand{\RecInstrScout}{\ensuremath{-}4.9\xspace}
\newcommand{\RecInstrScoutSE}{2.1\xspace}
\newcommand{\RecMemoryCost}{9.0\xspace}
\newcommand{\RecMemoryCostSE}{5.0\xspace}
\newcommand{\RecMemoryDur}{14.8\xspace}
\newcommand{\RecMemoryDurSE}{6.3\xspace}
\newcommand{\RecMemoryFail}{0.0\xspace}
\newcommand{\RecMemoryFailSE}{0.5\xspace}
\newcommand{\RecSkillFail}{0.1\xspace}
\newcommand{\RecSkillFailSE}{0.9\xspace}
\newcommand{\RelCorrect}{1\xspace}
\newcommand{\RelCorrectHi}{5.0\xspace}
\newcommand{\RelCorrectLo}{\ensuremath{-}2.9\xspace}
\newcommand{\RelFail}{\ensuremath{-}20\xspace}
\newcommand{\RelFailAbs}{20\xspace}
\newcommand{\RelFailHi}{\ensuremath{-}12.6\xspace}
\newcommand{\RelFailLo}{\ensuremath{-}27.7\xspace}
\newcommand{\RelMove}{4\xspace}
\newcommand{\RelMoveHi}{8.0\xspace}
\newcommand{\RelMoveLo}{\ensuremath{-}0.3\xspace}
\newcommand{\RobCleanAbs}{2.2\xspace}
\newcommand{\RobEarlyAbs}{1.8\xspace}
\newcommand{\RobEditAbs}{1.7\xspace}
\newcommand{\RobLaterAbs}{2.1\xspace}
\newcommand{\RobMixersAbs}{1.9\xspace}
\newcommand{\RobPrevAbs}{2.1\xspace}
\newcommand{\RoleBuildBfull}{\ensuremath{-}0.5\xspace}
\newcommand{\RoleBuildSEfull}{0.9\xspace}
\newcommand{\RoleDiff}{\ensuremath{-}0.2\xspace}
\newcommand{\RoleDiffSE}{0.7\xspace}
\newcommand{\RoleDiffsess}{\ensuremath{-}0.9\xspace}
\newcommand{\RoleDiffsessSE}{0.7\xspace}
\newcommand{\RoleGeneralBfull}{\ensuremath{-}0.7\xspace}
\newcommand{\RoleGeneralSEfull}{0.7\xspace}
\newcommand{\RoleNonsearchBAbs}{1.4\xspace}
\newcommand{\RoleNonsearchSE}{0.4\xspace}
\newcommand{\RoleReviewBfull}{\ensuremath{-}0.6\xspace}
\newcommand{\RoleReviewSEfull}{0.8\xspace}
\newcommand{\RoleSearchBfullAbs}{1.7\xspace}
\newcommand{\RoleSearchBsessAbs}{1.7\xspace}
\newcommand{\RoleSearchSEfull}{0.5\xspace}
\newcommand{\RoneBfull}{\ensuremath{-}1.8\xspace}
\newcommand{\RoneBfullAbs}{1.8\xspace}
\newcommand{\RoneBnegfullAbs}{2.2\xspace}
\newcommand{\RoneBnegsessAbs}{1.8\xspace}
\newcommand{\RoneBraw}{\ensuremath{-}2.9\xspace}
\newcommand{\RoneBsess}{\ensuremath{-}1.4\xspace}
\newcommand{\RoneDosekFourAbs}{1.7\xspace}
\newcommand{\RoneDosekOneAbs}{1.5\xspace}
\newcommand{\RoneDosekTwoThreeAbs}{2.4\xspace}
\newcommand{\RoneErrB}{\ensuremath{-}0.3\xspace}
\newcommand{\RoneErrSE}{0.2\xspace}
\newcommand{\RoneMeanFail}{8.8\xspace}
\newcommand{\RoneN}{45,471\xspace}
\newcommand{\RoneRelfull}{20\xspace}
\newcommand{\RoneRelraw}{33\xspace}
\newcommand{\RoneTestB}{0.3\xspace}
\newcommand{\RoneTestMean}{4.2\xspace}
\newcommand{\RoneTestSE}{0.8\xspace}
\newcommand{\RoneTextBAbs}{1.1\xspace}
\newcommand{\RoneTextMean}{6.4\xspace}
\newcommand{\RoneTextSE}{0.3\xspace}
\newcommand{\RthreeBreakEven}{1.36\xspace}
\newcommand{\RthreeFailOnlyBAbs}{0.0185\xspace}
\newcommand{\RthreeFailOnlyBSE}{0.0055\xspace}
\newcommand{\RthreeFailOnlyPer}{54\xspace}
\newcommand{\RthreeRejOnlyBAbs}{0.0047\xspace}
\newcommand{\RthreeRejOnlyBSE}{0.0023\xspace}
\newcommand{\RthreeSOne}{91.0\xspace}
\newcommand{\RthreeSThree}{98.2\xspace}
\newcommand{\RthreeSTwo}{97.0\xspace}
\newcommand{\RthreeStrictNChains}{20,181\xspace}
\newcommand{\RthreeStrictReportsB}{\ensuremath{-}0.012\xspace}
\newcommand{\RthreeStrictReportsBSE}{0.040\xspace}
\newcommand{\RtwoN}{42,721\xspace}
\newcommand{\RtwoNTok}{42,703\xspace}
\newcommand{\RtwoNoneAnyAbs}{1.9\xspace}
\newcommand{\RtwoSearchAnyAbs}{1.8\xspace}
\newcommand{\RtwoStepsAnyAbs}{1.7\xspace}
\newcommand{\RtwoTimeAnyAbs}{2.4\xspace}
\newcommand{\RtwoTimeallAnyAbs}{2.2\xspace}
\newcommand{\RtwoTimeallAnySE}{0.4\xspace}
\newcommand{\RtwoTokhiAnyAbs}{2.3\xspace}
\newcommand{\RtwoTokloAnyAbs}{2.1\xspace}
\newcommand{\ShareAskedInstr}{20\xspace}
\newcommand{\ShareAskedMemory}{9\xspace}
\newcommand{\ShareClaudeSessions}{69\xspace}
\newcommand{\ShareEpisodesDelegated}{14.8\xspace}
\newcommand{\ShareMainDelegated}{13.3\xspace}
\newcommand{\ShareRoleBuild}{20\xspace}
\newcommand{\ShareRoleGeneral}{21\xspace}
\newcommand{\ShareRoleReview}{19\xspace}
\newcommand{\ShareRoleSearch}{39\xspace}
\newcommand{\ShareSessionsSpawnCC}{48\xspace}
\newcommand{\ShareSpawnAsync}{36\xspace}
\newcommand{\ShareSpawnCustom}{26\xspace}
\newcommand{\ShareSpawnParallel}{46\xspace}
\newcommand{\ShareSpawnUsage}{54\xspace}
\newcommand{\ShareTeamAgentdef}{51\xspace}
\newcommand{\ShareTeamInstr}{28\xspace}
\newcommand{\ShareUserAsked}{4.5\xspace}
\newcommand{\SizeInterAbs}{1.0\xspace}
\newcommand{\SizeInterSE}{1.1\xspace}
\newcommand{\SoloGradSteps}{0.09\xspace}
\newcommand{\SoloGradStepsSE}{0.20\xspace}
\newcommand{\SoloGradTime}{0.34\xspace}
\newcommand{\SoloGradTimeSE}{0.14\xspace}
\newcommand{\SoloGradToklo}{0.33\xspace}
\newcommand{\SoloGradTokloSE}{0.19\xspace}
\newcommand{\TextAgreeFail}{38\xspace}
\newcommand{\TextAgreeNon}{1\xspace}
\newcommand{\TimeClsNewEarly}{\ensuremath{-}1.6\xspace}
\newcommand{\TimeClsNewEarlySE}{1.2\xspace}
\newcommand{\TimeClsNewInter}{0.0\xspace}
\newcommand{\TimeClsNewInterSE}{1.6\xspace}
\newcommand{\TimeClsOtherEarly}{0.0\xspace}
\newcommand{\TimeClsOtherInter}{\ensuremath{-}2.9\xspace}
\newcommand{\TimeClsReviseEarly}{1.2\xspace}
\newcommand{\TimeClsReviseEarlySE}{1.4\xspace}
\newcommand{\TimeClsReviseInter}{\ensuremath{-}3.6\xspace}
\newcommand{\TimeClsReviseInterSE}{1.7\xspace}
\newcommand{\TimeEarly}{\ensuremath{-}0.1\xspace}
\newcommand{\TimeEarlySE}{0.6\xspace}
\newcommand{\TimeInterAbs}{2.5\xspace}
\newcommand{\TimeInterSE}{0.7\xspace}
\newcommand{\TimeIntersess}{\ensuremath{-}2.6\xspace}
\newcommand{\TimeIntersessSE}{0.8\xspace}
\newcommand{\TimeJointLate}{\ensuremath{-}2.7\xspace}
\newcommand{\TimeJointLateSE}{0.8\xspace}
\newcommand{\TimeJointLoad}{0.5\xspace}
\newcommand{\TimeJointLoadSE}{0.7\xspace}
\newcommand{\TimeLateLoad}{0.3\xspace}
\newcommand{\TimeLateLoadSE}{0.9\xspace}
\newcommand{\TimeOtherEarly}{0.1\xspace}
\newcommand{\TimeOtherLate}{\ensuremath{-}1.8\xspace}
\newcommand{\TimeSearchEarly}{0.0\xspace}
\newcommand{\TimeSearchLate}{\ensuremath{-}2.7\xspace}
\newcommand{\WordsPosCorr}{0.77\xspace}

\newcommand{\AuditCorrFailedDeleg}{12\xspace}
\newcommand{\AuditCorrFailedSolo}{21\xspace}
\newcommand{\AuditCorrRedirect}{51\xspace}
\newcommand{\AuditCorrectDelegAccepted}{39\xspace}
\newcommand{\AuditCorrectDelegFailed}{12\xspace}
\newcommand{\AuditCorrectSoloAccepted}{36\xspace}
\newcommand{\AuditCorrectSoloFailed}{21\xspace}
\newcommand{\AuditFailDelegAccepted}{3\xspace}
\newcommand{\AuditFailDelegFailed}{70\xspace}
\newcommand{\AuditFailSoloAccepted}{5\xspace}
\newcommand{\AuditFailSoloFailed}{68\xspace}
\newcommand{\AuditImpliedDeleg}{12.6\xspace}
\newcommand{\AuditImpliedGapAbs}{4.7\xspace}
\newcommand{\AuditImpliedGapDrop}{\ensuremath{-}4.2\xspace}
\newcommand{\AuditImpliedGapHi}{3.5\xspace}
\newcommand{\AuditImpliedGapLo}{\ensuremath{-}12.7\xspace}
\newcommand{\AuditImpliedGapYes}{\ensuremath{-}5.6\xspace}
\newcommand{\AuditImpliedSolo}{17.3\xspace}
\newcommand{\AuditLabelDeleg}{6.3\xspace}
\newcommand{\AuditLabelGapAbs}{3.0\xspace}
\newcommand{\AuditLabelSolo}{9.2\xspace}
\newcommand{\AuditN}{311\xspace}
\newcommand{\AuditNonDelegAccepted}{75\xspace}
\newcommand{\AuditNonDelegFailed}{5\xspace}
\newcommand{\AuditNonSoloAccepted}{74\xspace}
\newcommand{\AuditNonSoloFailed}{3\xspace}
\newcommand{\AuditPrecDeleg}{70\xspace}
\newcommand{\AuditPrecSolo}{68\xspace}
\newcommand{\AuditRejectDelegAccepted}{30\xspace}
\newcommand{\AuditRejectDelegFailed}{24\xspace}
\newcommand{\AuditRejectSoloAccepted}{24\xspace}
\newcommand{\AuditRejectSoloFailed}{32\xspace}
\newcommand{\AuditRelAgreeFailed}{91\xspace}
\newcommand{\AuditRelKappaAccepted}{0.84\xspace}
\newcommand{\AuditRelKappaBinFailed}{0.93\xspace}
\newcommand{\AuditRelKappaFailed}{0.84\xspace}
\newcommand{\AuditRelKappaRedirect}{0.80\xspace}
\newcommand{\AuditRelN}{99\xspace}
\newcommand{\AuditSameCorrect}{90\xspace}
\newcommand{\AuditSameNon}{87\xspace}
\newcommand{\AuditUnclear}{8\xspace}

\title{Do AI Agent Teams Earn Their Keep?\\What Recursive Collective Intelligence\\Can Take Over from Human Oversight}

\author{
  Zihan Chen \\
  Stevens Institute of Technology \\
  Hoboken, NJ, USA \\
  \texttt{zchen61@stevens.edu} \\
  \And
  Di Zhu \\
  Stevens Institute of Technology \\
  Hoboken, NJ, USA \\
  \texttt{dzhu1@stevens.edu} \\
  \And
  Lei Nico Zheng \\
  University of Massachusetts Boston \\
  Boston, MA, USA \\
  \texttt{lei.zheng@umb.edu} \\
}

\begin{document}
\maketitle

\begin{abstract}
AI agents built on large language models delegate work to other AI agents, forming multi-agent
teams, while human oversight stays with the person who delegated. Recursive Collective Intelligence (RCI) supplies a yardstick for such teams: a group earns credit only when it
beats the same agents working apart at equal budget, and a recursively intelligent group lifts its next generation
through its own output without a teacher, the collective counterpart of single-agent recursive self-improvement. Evaluation practice credits a team for beating a single attempt. Delegation theory suggests that a team can check work only against criteria in the system or already stated, not those the person has not stated. This paper reports a field test of RCI, applying the equal-budget ladder to \NEpisodesMain episodes of
software work by \NDevelopersMain developers whose coding agent can delegate to subagents, with the developer's
next message as the verdict. Delegated episodes draw about a fifth fewer failure reports than comparable solo
episodes. The gap holds within sessions, at the moment of delegation, and among episodes of similar time, steps or tokens, and an audit of the labels finds no sign of differential error.
Corrections, through which the developer steers the work, do not detectably fall, even when subagents' briefs carry more of the developer's words, and a lone agent that the developer asks again resolves more tasks at the estimated cost of one delegated attempt. The gain does not detectably depend on whether subagents search, build or review
and appears only after a session's opening requests. Notes that agents write for later sessions
do not lift those sessions. Agent teams take over part of detection, not direction: collective intelligence
among agents stops at the criteria the person holds, and the yardstick for agent teams in organizations is the
person's option to ask again.
\end{abstract}


\section{Introduction}\label{sec:intro}

AI agents now hand work to other AI agents. A developer who asks a coding agent to fix a bug may, without
directing it, set off a small team: the agent sends one subagent to search the codebase, another to draft a test
and a third to review the change, then assembles their reports into its answer. In the sessions studied here, \ShareSessionsSpawnCC\% of those in which the agent used tools contain at least one such hand-off.
Products now offer teams of agents as a feature, and the costs follow the team: every subagent reads, reasons and writes on the user's bill, and delegated work takes longer to come back. Meanwhile the person who delegated the work still
reads what comes back and decides whether it is right. How much of that human oversight a team of agents can take
over is the question of this paper.

Whether such teams are worth what they cost is not obvious, and part of the reason is that more agents means more
computation. Sampling the same model several times and taking a vote already beats a single answer
\citep{wang2023selfconsistency}, so a team that beats one agent may simply have spent more. \citet{he2026recursive}
propose a yardstick that removes the confusion. Their \emph{equal-budget ladder} credits a group of agents only
against the same agents working apart with the same budget. The group must beat first one agent, then a vote of as
many independent agents as the budget pays for, and finally the chance that at least one of those agents gets it
right. Their experiments show that interaction climbs the ladder when it moves information split
across agents.

They also define \emph{Recursive Collective Intelligence} (RCI): a group whose own output, with no teacher and no
external labels, makes its next generation better at equal cost. RCI is the collective counterpart of recursive
self-improvement (RSI), in which a single model improves itself, and it answers two limits of that approach.
Methods for self-improvement by a single model, \citet{he2026recursive} observe, rely on external feedback, in the form of labels or verifiers, and judge one model at a time. Among published studies of recursive self-improvement that claim a better improvement procedure, few compare procedures that start from the same artifacts at a matched budget \citep{chen2026auditing}. In RCI the group's own protocol stands in for the
teacher, and a gain counts only against the same agents working apart at equal cost. Where the decisive facts are
split across agents, collective training stays above single-agent self-training in every generation
\citep{he2026recursive}. This paper takes its starting point from that framework and carries it from the
laboratory to work that people delegate.

The prevailing evaluation practice credits a team of agents for beating a single attempt, and products now add teams
of agents to software review on the promise that agents catch problems human reviewers miss
\citep{he2026recursive, anthropic2026code}. Delegation theory in information systems suggests a limit to what
such teams can take over \citep{baird2021next}. A person who delegates to an agentic artifact oversees it by
intervening after each hand-back in two ways: by reporting that the work does not work, and by redirecting it toward
what the person wants.
The first is detection; the second is direction, and it rests on criteria the work must meet. A team of agents can
check the work against criteria in the system (code, tests, error messages) and against those the person has stated,
but not against criteria the person has not stated. People often hold information that an AI system lacks \citep{balakrishnan2026human}, and part of what they want reaches the system only as they adapt their requests \citep{jahani2026prompt}. On this account a team can lower failure reports without
lowering the person's steering, and a lone agent that the person simply asks again, with the person's next message
in hand, can do better than the team. Which account holds for real delegation is an open question. Information
systems research has begun to theorize delegation to agentic artifacts and by them
\citep{baird2021next, stelmaszak2025algorithms, fechner2025triadic} but has no evidence on what happens to the
person's interventions when an artifact delegates to other artifacts.

This paper takes the RCI yardstick to the field and uses it to set the two accounts against each other. It studies
\NEpisodesMain episodes of real coding work by \NDevelopersMain developers with a widely used coding agent, drawn
from a public dataset of recorded sessions \citep{baumann2026swechat}. An episode is one request and everything the
agent does until it hands back. The developer's next message is the verdict: it moves on, steers the work with a correction, rejects it, or reports that the work failed. For every hand-off to a subagent the data record what the subagent was
asked to do and, for about half of them, how many tokens, steps and seconds it used. The paper builds a field version of
each rung of the ladder, asks which of the person's verdicts delegation changes, and tests recursion: whether the
instruction files, skills and memory files that agents write for later sessions make those sessions better.

The findings favor the account in which the person's criteria set the limit. First, delegated episodes clear the
first two rungs. With controls for what the data record before the agent starts, a delegated episode draws \RoneBfullAbs percentage points fewer failure reports, \RelFailAbs\% of the sample mean of \RoneMeanFail\%. The gap holds
within sessions, against episodes still working alone at the moment of delegation, and against solo episodes in the same bins of time, agent steps or tokens. An audit of the outcome labels, with delegation masked in the agent's reply, finds no sign that label error produces it, and failure reports stay lower over the prompts that follow. Second, the gain is in detection. Corrections change by \RelCorrect\% (the 95\% interval
rules out a fall of more than about three percent), acceptance without pushback does not detectably rise, and briefs that carry more of the developer's stated words do not lower corrections. The pattern is consistent with corrections that carry criteria the developer had not stated. Third, on average delegated attempts fall short of the interactive
retry. A delegated attempt costs more than the break-even of \RthreeBreakEven solo attempts in time, steps and tokens. Task starts that the agent begins alone, scored through two attempts, are resolved \CommonLenMarginAbs percentage points more often than starts with one delegated attempt (\CommonLenMarginSoloAbs when the second attempt also stays solo), and the ordering holds within every tested cap on elapsed time. What a team
buys is about one fewer failure report for every \RthreeFailOnlyPer tasks. Fourth, the gain shows no detectable dependence on whether subagents are sent to search, build or review, on the size of the codebase, or on how full the lead agent's context is; it appears only after a session's opening requests.

The recursive part of RCI does not appear. After an agent first edits the files that later sessions load, those sessions draw no fewer failure reports, and after a developer's first memory edit later sessions run longer. Shared notes that the agent wrote with no request in the developer's prompts are followed by more failure reports; notes the developer asked for are followed by no detectable change. Without a teacher, the notes reorganize the next generation without
lifting it.

The paper makes three contributions. First, it extends RCI's information-structure condition from agents to the
people who delegate to them. In the laboratory, interaction pays when it moves facts split across agents. In the
field, the work must also meet criteria held by the person, which no agent interaction can move.
\Cref{prop:boundary} states this boundary formally: no organization of agents, at any budget, can exceed what the
system's information and the person's stated words allow, and the person's next message can raise that limit. The
yardstick for agent teams in organizations is therefore not a vote of independent agents but the person's option
to ask again. Second,
it adds a distinction to delegation theory. When artifacts delegate to artifacts, the delegator's post-hand-back
interventions split into detection and direction, and only detection passes, in part, to the artifacts. Third, it
shows how much the yardstick matters for evaluating agentic systems: compared with solo episodes of the same
developer and nothing else, teams would appear to cut failure reports by \RoneRelraw\% of their mean rate, and against the interactive retry they fall short. The findings point to three design levers: evaluate agent teams at equal budget against a lone
agent that is simply asked again; invest in the channels through which people state their criteria, not only in more
agents; and test the notes agents write for each other before keeping them.

\section{Theory and Hypotheses}\label{sec:background}

\subsection{Delegation to agentic artifacts, and delegation among them}

Information systems research has begun to treat AI systems as agents to which people delegate rather than as tools
they use. \citet{baird2021next} describe this as delegation to and from agentic IS artifacts: a person hands a
goal to an artifact that decides how to pursue it, and the outcome depends on how the artifact's capabilities
match the task and on how the person appraises what comes back. Field and experimental studies have since
examined who delegates what to AI and how well. People judge their own knowledge poorly and therefore delegate knowledge work to AI badly \citep{fugener2022cognitive}. Their willingness to delegate drifts with their appraisal of earlier results \citep{liu2025find}. In an experiment they delegated more effectively when told both how certain the system was and whether it had been right, while either signal alone did not help \citep{taudien2026enhancing}. In software work, AI assistants raise developers' output
\citep{peng2023impact, cui2026effects}, and in open-source projects the extra code comes with more time spent coordinating, reviewing and integrating, so that coordination and integration may become the more important constraints once producing code gets cheap \citep{song2026impact}.

Agentic artifacts now delegate in turn. At a ride-hailing platform, algorithms delegate work to many humans and
distribute appraisal and coordination among them \citep{stelmaszak2025algorithms}. In health care, an agentic
companion that hands tasks between patient and doctor turns a dyad into a triad and changes what each party does
\citep{fechner2025triadic}. Coding agents go
further: the artifact that receives a request hands parts of it to other artifacts, its subagents, and assembles
their reports. The person rarely asks for this second delegation (the opening prompt asks for subagents in
\ShareUserAsked\% of the delegated episodes studied here) and seldom directs it, but keeps the role that
delegation theory assigns to the delegator: appraising the work that comes back and deciding what to do next.

After a hand-back the person intervenes in two observable ways, and the distinction carries the argument of this
paper. A \emph{failure report} says that the work does not work; it is the person's evaluation of the outcome,
part of what delegation theory calls appraisal. A \emph{correction} says that the work, whether or not it runs, is
not what the person wanted and what the next round should do instead; it coordinates the next round. This paper
calls the first kind of intervention \emph{detection} and the second \emph{direction}. Both are frequent: in more than
20,000 real coding sessions, developers' pushback against agents concerns how the agent read the project,
interpreted the request and followed the project's rules as well as whether its code ran, and most visible
resolutions required an explicit correction from the developer \citep{tang2026coding}. Research on human oversight
of language models treats oversight as detection, catching errors that would otherwise pass review
\citep{fu2026knowing}. Direction draws on something else: the criteria the work must meet.

A team of agents can act only on criteria it can reach. Some are in the system: the code, the tests, the error
messages, the conventions visible in the files. Some the person has stated to the lead agent, which can pass them
to a subagent in its brief; a subagent starts with a fresh context and sees only that brief and what it reads for
itself (\cref{sec:setting}). And some the person has not stated, either because they were never written down or
because the person forms them on seeing the work. People often hold such private information, and it can improve on what an algorithm recommends \citep{balakrishnan2026human}. The gains from a better generative model depend in part on users adapting what they ask, and automated rewriting of their requests did not replace that adaptation: it helped a little on an open-ended task and hurt on a task that needed precise control \citep{jahani2026prompt}. Criteria of the third kind reach the agents
only through the person's next message. Complementarity between people and AI can arise from a difference in what
they know as well as from a difference in what they can do \citep{hemmer2025complementarity}. In a hidden-profile experiment with an AI team member, teams decided better than human-only teams only when the AI held all the relevant information \citep{zercher2026teams}.

\subsection{Two accounts of what a team of agents changes}

The question this paper asks is which part of the person's appraisal a team of agents takes over, and whether what
it takes over is worth its cost. Two accounts give different answers.

\paragraph{Account A: agent teams as a substitute for review.} Groups can be more capable than their members. They can pool information that no member holds alone, although their discussions tend to dwell on what members already share \citep{stasser1985pooling}. Groups of diverse problem solvers can outperform groups of the ablest ones \citep{hong2004groups}. And a group's performance reflects a collective intelligence that depends more on how members work together than on their individual abilities \citep{woolley2010evidence, riedl2021quantifying}. Language-model agents
inherit both the promise and its accounting problem: every additional agent is additional computation, and more
computation alone helps, because a vote over several samples beats one answer \citep{wang2023selfconsistency,
li2024more} and the chance that one of several samples is right grows with their number \citep{brown2024large}.
Multi-agent debate improves on a single agent \citep{du2024improving} but does not reliably beat a vote over independent answers \citep{smit2024should, choi2025debate}. Agent evaluations that look only at accuracy reward needlessly complex and costly systems \citep{kapoor2025ai}. Adding agents helps on some tasks and hurts on others \citep{kim2025towards}, and the gains of multi-agent systems over a single agent are often small \citep{cemri2025why}. In repository construction, parallel subagents add a few points of test pass rate
at up to several times the cost, and with one of the models tested, most of their gain on hard tasks is recovered by telling a single agent to probe the reference program first \citep{lyu2026parallel}. \citet{he2026recursive} turn these observations into a yardstick, the
\emph{equal-budget ladder}. Write $Y$ for a group's accuracy, $V(n)$ for the accuracy of a majority vote of $n$
independent agents and $T(n)$ for their pass@$n$, the chance that at least one of them is right. A group that
spends the tokens of $n_B$ independent agents reaches the first rung when it beats one agent, $Y > V(1)$, the
second when it beats their majority vote, $Y > V(n_B)$, and the third when it beats their pass@$n_B$,
$Y > T(n_B)$. Their Proposition 1 shows that no rule that selects among independent answers can exceed $T(n)$, and a group is placed on a rung when sequential paired one-sided tests at the 0.025 level confirm that rung and those below it.
Their experiments show that interaction climbs the ladder when it moves facts split across
agents, and they define \emph{Recursive Collective Intelligence} (RCI): a group whose own output, without a
teacher or external labels, makes its next generation better at equal cost. \citet{he2026recursive} also document
the evaluation practice their yardstick corrects: multi-agent systems are credited for beating one agent. The same
logic underlies products that add teams of agents to software review on the promise that agents find problems
human reviewers miss, with approval left to the developer \citep{anthropic2026code}. On this account a team is
the better use of a budget once it beats a single attempt, and its gain should be largest where the system's
information is most dispersed: in larger codebases, for hand-offs that gather information, and when the lead agent
can hold least of it. Neither the laboratory evidence nor these product claims say that teams reduce how much a
person must steer the work; that question is open.

\paragraph{Account B: the team acts on the criteria it can reach.} Delegation theory locates part of what the work
must satisfy with the delegator \citep{baird2021next}. A second layer of delegation adds workers that can check the
work against the criteria in the system and those the person has stated, but not against criteria the person has
not stated. In code review, human reviewers already give kinds of feedback that review agents do not
\citep{zhong2026human}. In the terms of the RCI framework, the person is a member of the collective whose unstated criteria no
agent interaction can forward. On this account delegation lowers failure reports more than corrections, because
corrections carry criteria the team could not reach. Carrying more of the person's stated words into the subagents'
briefs should not lower corrections, because what corrections add is not in those words. The gain should depend less
on how dispersed the system's information is than on how much of the work's criteria the person has already stated,
which grows over a session. And the person's option to ask again is a strong competitor, because the person's next
message is the channel through which unstated criteria enter.

\subsection{The boundary in formal terms}\label{sec:formal}

The ladder holds fixed a quantity on which the two accounts differ: what the agents can know about the task. The
statement below makes that quantity explicit. It was written after the analysis, to state Account B's premise
exactly, and it makes no prediction of its own.

Let a task be a draw $(s, r, \theta)$, where $s$ is the information in the system, $r$ is what the person has
stated and $\theta$ collects the criteria the person holds and has not stated, including how the person would
judge work not yet seen. A hand-back $a$ from a nonempty finite set $\mathcal{A}$ succeeds when
$W(a, s, r, \theta) = 1$. An \emph{organization of agents} $\pi$ is any procedure whose members read only $s$ and
$r$ and otherwise draw on their own randomness, which is independent of $\theta$ given $(s, r)$: a lone agent,
independent agents with a selection rule, or a team with any protocol and any budget. Its hand-back is $a_\pi$ and its accuracy is $Y_\pi = \Pr[W(a_\pi, s, r, \theta) = 1]$. The \emph{reach} of the agents is the accuracy of the best hand-back
that $s$ and $r$ allow,
\begin{equation}
  C = \mathbb{E}\Bigl[\,\max_{a \in \mathcal{A}} \Pr\bigl[W(a, s, r, \theta) = 1 \mid s, r\bigr]\Bigr].
  \label{eq:reach}
\end{equation}

\begin{proposition}[Boundary of collective intelligence among agents]\label{prop:boundary}
\emph{(i)} Every organization of agents satisfies $Y_\pi \le C$, whatever its size, protocol and budget.
\emph{(ii)} $C \le C^{*}$, the probability that some hand-back succeeds, with equality when $\theta$ is determined
by $(s, r)$. \emph{(iii)} Let $a_1$ be a first hand-back of an organization of agents, comprising everything the
person sees of the agents' work, and let $m$ be the person's message on it, which depends on the agents' randomness
only through $a_1$. A hand-back that also uses $(a_1, m)$ has reach
$C_m = \mathbb{E}\bigl[\max_{a \in \mathcal{A}} \Pr[W(a, s, r, \theta) = 1 \mid s, r, a_1, m]\bigr] \ge C$, with
strict inequality unless, for almost every $(s, r, a_1)$, a single hand-back is best for almost every message.
\end{proposition}

The proof is in \cref{app:proof}. Part (i) is the boundary. Interaction can bring a group closer to its reach, as
it does in the laboratory when it moves facts split across agents, and nothing the agents exchange among themselves
takes the group past it. Part (ii) locates the laboratory: there the answer key is a function of the task and no
person holds criteria back, so $C = C^{*}$ and the ladder compares organizations below a ceiling they share. In
delegated work the shortfall of a lone agent with accuracy $Y_1$ has two parts,
\begin{equation}
  C^{*} - Y_1 = \underbrace{(C - Y_1)}_{\text{within the agents' reach}}
              + \underbrace{(C^{*} - C)}_{\text{beyond it}},
  \label{eq:split}
\end{equation}
and a team, at any budget, can work only on the first.

Part (iii) is why the person's feedback changes the benchmark. Pass@$n$ is the probability that at least one of
$n$ answers is right, and turning it into a hand-back takes a verifier that recognizes the right one. In the field
that verifier is the person, and each verdict is a message. A lone agent that is asked again ends with its first
hand-back if the person accepts it and with its second otherwise. That final hand-back uses $(a_1, m)$, so it is bounded by $C_m$, which can exceed $C$. Whether an actual retry does better than an actual team is the empirical question of the
third rung. The same logic applies across sessions: a note that agents write from their record of earlier sessions
can pass that record's information to a successor that lacks it, and it adds nothing about the person's criteria
beyond what the record contains.

The two accounts are two regimes of this framework. Account A takes the part beyond the agents' reach to be
negligible, as it is in the laboratory, so that more agents and more interaction are the way to close the
shortfall. Account B takes it to be material and conjectures that the two parts map onto the person's two
interventions: failures that the system's information and the stated request can reveal lie within the agents'
reach, and corrections carry criteria that lie beyond it. The proposition fixes ceilings, not how large either part
is or how close any organization comes to them. The hypotheses take up those empirical questions.

\subsection{Hypotheses}

Real delegation differs from the laboratory in three ways that shape the tests: a field comparison cannot run
the same task twice, the budget has more than one currency, and the grader is a person. The first two
hypotheses state the first two rungs in field terms; the others set the two accounts against each other.

\textbf{H1 (first rung).} Episodes in which the agent delegates to subagents are less likely to draw a failure
report than comparable episodes in which it works alone.

\textbf{H2 (second rung).} The advantage remains when delegated episodes are compared with solo episodes in the same bins of time, agent steps or tokens.

\textbf{H3 (detection and direction).} \emph{Account B}: relative to their rates, delegation lowers failure reports
more than corrections, and carrying more of the person's stated words into the subagents' briefs does not lower
corrections. Account A makes no prediction about corrections; a team that substitutes for review would lower
failure reports and leave the person's steering as it was, or lower it too.

\textbf{H4 (third rung, the interactive retry).} In the field, selecting the right attempt, as pass@$n_B$ assumes, takes a verifier, and the verifier is the person: after a failure, the person says so and the agent tries again, with whatever the person adds. This
comparison is not the laboratory's pass@$n_B$, because the attempts are sequential and the person can add
information; it is the alternative that a person who delegates actually has, and by \cref{prop:boundary} it is bounded by $C_m$, which can exceed the agents' reach. \emph{Account A}: at the same budget,
a delegated attempt matches or beats a lone agent that the person asks again. \emph{Account B}: the lone agent asked
again does better.

\textbf{H5 (where the gain arises).} \emph{Account A}: the gain is largest for hand-offs that gather the
system's information (search hand-offs), in larger codebases, and when the lead agent's context is already full.
\emph{Account B}: the gain depends on none of these and grows as the person states more of the work's criteria
during the session.

\subsection{Recursion with and without a teacher}

The idea that a system can improve the process that improves it is old \citep{good1966speculations,
schmidhuber2003goedel}. In current practice, recursive self-improvement (RSI) means a single model that trains on its own filtered rationales or answers \citep{zelikman2022star, huang2023large}, or a scaffold around a model that rewrites its own improver \citep{zelikman2024self}. \citet{he2026recursive} describe self-improvement methods as scoring outputs with labels or verifiers and evaluating each model on its own; some, such as that of \citet{huang2023large}, filter by the model's own agreement instead of labels. \citet{chen2026auditing} find that, among studies that claim a better improvement procedure, few compare procedures that start from identical artifacts at a matched budget. RCI moves recursion to the group and drops the
teacher: the group's own output, with no external labels, lifts its next generation. \citet{he2026recursive} establish it in two ways. In training, two generations that learn from turns verified by the group's own protocol climb the ladder on their hidden-profile benchmark, and the second beats a control trained on the base model's turns. On three further benchmarks a generation is released only when it beats its parent on fresh problems, and four to six successive generations pass that gate. At test time, a group that follows organization instructions written by its own model moves from the second rung to the third, in a comparison the authors call descriptive. Set against single-agent
self-training under the same caps, collective training stays ahead in every generation where the decisive facts
are split across agents. The authors trace the advantage to information: ``A collective learns what
individuals cannot learn alone when its work contains information that no individual can gather alone''
\citep{he2026recursive}. The advantage of RCI over RSI, like the advantage of a team over a vote, comes from
information that sits somewhere in the group.

The field counterpart of the self-written prompt is ordinary. Agents now write the instruction files, skills,
subagent definitions and memory files that later sessions load at startup. Organizations store what they learn in
routines and documents that shape later action \citep{levitt1988organizational, walsh1991organizational}; these
files are organizational memory written by machines for machines. When an agent edits them on its own initiative,
its output becomes part of the next generation's starting state with no teacher in the loop; when it edits them at
the person's request, the note carries some of the person's information.

\textbf{H6 (recursion).} \emph{Account A}: sessions that start after an agent has written such files draw fewer
failure reports and spend less than sessions before, and more so when the files came out of team work.
\emph{Account B}: notes the agent writes on its own initiative, which carry no new criteria from the person, need not
lift later sessions; notes written at the person's request may.

\paragraph{How the accounts were developed.} The equal-budget comparisons (H1, H2, H4) follow the RCI yardstick
and were set before the analysis; Account B's prediction of the direction of H4 came with the account. The distinction between detection and direction, and with it Account B, was
articulated after the first comparisons showed that delegation moved failure reports but not corrections. The tests
of H3 that carry Account B's distinctive content (the transmission of stated words into briefs), the prompt-length test of H5 and
the split of H6 by who asked for a note were run afterwards, as tests the account could fail. A fresh sample, or a
harness experiment that varies what reaches the subagent, can challenge all of them.

\section{Setting and Data}\label{sec:setting}

\subsection{Teams of agents in a coding assistant}

The setting is Claude Code, a command-line coding agent. A developer types a request in a terminal. The
agent then works through tool calls: it reads and searches files, runs shell commands and tests, and edits
code, until it hands control back with a reply. The developer reads the reply and writes the next request,
which may accept the work, redirect it, or report that it failed.

During its work the agent can hand part of the job to a subagent. In the words of the harness's
documentation, a subagent ``does that work in its own context and returns only the summary'', and ``[e]ach subagent starts with a fresh, isolated context window'' that does not contain the conversation history or the files the lead has already read \citep{anthropic2026subagents}. The documented exception is a fork, which inherits the lead's conversation. The lead writes a task description, the
subagent works through its own tool calls, and the lead sees only the report that comes back, not the
subagent's reading or intermediate steps. The lead can start several subagents in one message, in which case
they run in parallel, and in later versions of the harness subagents can run in the background while the lead
continues, their results arriving as a notification. The harness ships with built-in subagent types: a
general-purpose agent ``for complex, multi-step tasks that require both exploration and action'', an
exploration agent ``optimized for searching and analyzing codebases'', and a planning agent that gathers
context before a plan; the exploration and planning agents cannot use the file-editing tools
\citep{anthropic2026subagents}. Developers can define their own types in files that describe a role and its
instructions, and plugins add further types, most often for code review.

The setting matches the abstraction in the RCI framework closely. The lead and its subagents run the same
model or a sibling model, they interact through the messages the harness passes between them and through the files they share, and the harness records the cost of the lead agent's calls and, for most foreground hand-offs, of the subagent's work. It differs in one respect that matters for this paper: the work is
graded not by an answer key but by a person who reads the result and decides what to say next.

The harness also gives agents a way to write for their successors. ``Each Claude Code session begins with a
fresh context window'', and instruction files such as \texttt{CLAUDE.md} together with an automatic memory
``carry knowledge across sessions''; the instruction files are read ``at the start of every session'', and the
automatic memory consists of ``notes Claude writes itself'' \citep{anthropic2026memory}. Skills and subagent
definitions are files of the same kind: instructions that a later session reads when it decides how to work and
whom to delegate to. When an agent edits one of these files, its own output becomes part of the starting state
of the next session. This is the field counterpart of the self-written prompt in the RCI framework, in which a
model writes organization instructions for its own next group. The documentation describes the current
release; the sessions studied here ran on earlier versions, in which the same mechanisms were present in
simpler forms.

\subsection{Data}

The data are SWE-chat \citep{baumann2026swechat}, a public research dataset of coding-agent sessions recorded by
developers who chose to log their sessions to public repositories. The release used here holds
\NSessionsData sessions by \NDevelopersData developers in \NReposData repositories, recorded between
\DataStart and \DataEnd. \ShareClaudeSessions\% of the sessions use Claude Code. For each session the data
hold the full conversation: every prompt, every tool call with its input, every tool result, and the token counts of the lead agent's model calls. Almost every user prompt carries a label that the dataset's authors assigned with a
language model, which says whether the prompt pushes back on the agent's previous work and how: a failure
report, a correction or redirection, a rejection, or no pushback. A second label of the same kind gives the
prompt's intent (debugging, creating new code, refactoring, understanding code, testing, version control
and other). \Cref{sec:design} adds an outcome that uses no model labels.

Hand-offs are recorded in two places. The lead agent's call to the subagent tool carries the subagent type,
a short description and the full task text. The tool result carries the subagent's report and, for most
hand-offs that run in the foreground, a usage line with the tokens in the subagent's context when it finished,
its number of tool calls and its running time. Hand-offs in the background return their report later through a notification, and their immediate result carries no usage line.

\subsection{Sample}

The unit of analysis is an \emph{episode}: one human-typed prompt and all of the agent's work until the next
human-typed prompt. Built-in commands of the harness (such as the command that compacts the context), notifications, hook messages and other system-generated text do not open an episode; commands that developers define to start work do, and so do review comments that an interface wraps around the developer's own words. When a session is resumed, or a log is copied to another repository, its earlier prompts appear again with the same identifier and timestamp. One copy of each prompt is kept, which sets aside \NReplayed replayed episodes and leaves \NEpisodesAll episodes in \NSessionsAll Claude Code sessions. Some logs also write earlier tool calls and their results again after a later prompt, with the original timestamps; a call or result stamped before the prompt of the episode in which it is logged is not counted in that episode. A \emph{working episode} is one in which the agent received at least one tool result. The main sample keeps working episodes that are followed by another human prompt with a label (so the developer's response is observed) and whose developer is identified. It holds
\NEpisodesMain episodes from \NSessionsMain sessions of \NDevelopersMain developers in \NReposMain
repositories. Among the Claude Code sessions in which the agent used tools, \ShareSessionsSpawnCC\% contain at least one hand-off (\NSpawnsCC hand-offs across all episodes), and \ShareEpisodesDelegated\% of working episodes do. A hand-off counts when its launch did not return an error: \NSpawnsFailed launches that the developer or a hook declined, or that failed, are not counted; the \NSpawnsNoResult launches for which the log records no result are counted. In the main sample, \NMainDelegated episodes (\ShareMainDelegated\%) contain a hand-off.

\section{Research Design}\label{sec:design}

\subsection{Measures}

\paragraph{Delegation and its kind.} An episode is \emph{delegated} when the lead agent hands at least one task to a subagent during it and the hand-off is launched. Each hand-off is assigned a role from the subagent's declared type and, for
general-purpose subagents, from the task the lead wrote. A hand-off is a \emph{search} hand-off when the
subagent is sent to read, search, explore, investigate or plan (the built-in exploration and planning
types, user-defined types with such names, and general-purpose hand-offs whose task begins with such a
verb); the subagent it sends is called a \emph{scout} below. It is a \emph{build} hand-off when the subagent is sent to implement, fix, write or change code, and a
\emph{review} hand-off when it is sent to review, verify, audit or test the lead's work. Remaining hand-offs
are \emph{general}. Of the \NSpawnsCC hand-offs in Claude Code sessions, \ShareRoleSearch\% are search,
\ShareRoleBuild\% build, \ShareRoleReview\% review and \ShareRoleGeneral\% general;
\Cref{app:roles} lists the rules and examples. A hand-off is \emph{parallel} when the lead starts it in the
same message as another hand-off.

\paragraph{Outcome: the developer's verdict.} The developer's next prompt is the verdict on the episode, as the dataset labels it. The main outcome is whether that prompt is labeled a \emph{failure report}, a message that says the agent's work did not work. Two further outcomes are a failure report or a rejection of the work, and whether the developer moves on
without any pushback; the second is a strict endpoint that also counts corrections and redirections against the
episode. Because these labels come from a language model, a fourth outcome uses none: whether the first 300
characters of the next prompt contain a phrase that reports a failure or a pasted error (``still not working'',
``doesn't work'', ``error'', ``traceback'' and similar; \Cref{app:roles}). The phrase measure flags
\TextAgreeFail\% of prompts labeled failure reports and \TextAgreeNon\% of prompts labeled as no pushback, so it is noisier, but it is built without the labels. Two mechanical outcomes complete the set: whether the last test run in
the episode fails, among episodes that run tests, and whether the last tool result of the episode is an error other than a call the developer declined.

\paragraph{Label audit.} The dataset's authors validated their labels against human coding
\citep{baumann2026swechat}; what matters here is whether the labels err differently after delegated and solo
episodes. A stratified sample of \AuditN hand-backs, about 40 delegated and 40 solo episodes for each of the four
labels, was coded with a written codebook (\cref{app:flow}). The coder saw the end of the agent's reply, with words that reveal delegation masked, and the developer's next message as written, and recorded whether
the message reports a failure (including a factual mistake in the work), accepts the work, or redirects it, with
``unclear'' allowed. A second, independent coding of \AuditRelN randomly drawn items gives Cohen's $\kappa$ of
\AuditRelKappaFailed for the failure code (\AuditRelAgreeFailed\% agreement), \AuditRelKappaAccepted for acceptance
and \AuditRelKappaRedirect for redirection. Reweighting each stratum by its share in the population gives the raw
failure rate implied by the codes for delegated and solo episodes.

\paragraph{Budget.} The budget of an episode is measured in four currencies. \emph{Elapsed time} runs from the prompt to the last recorded event of the episode and approximates how long the developer waits. \emph{Agent steps} count the tool calls
of the lead agent and of its subagents. \emph{Tokens} add the tokens the lead agent processed in all its model
calls to the tokens the harness reports for each subagent. The harness reports the size of a subagent's
context when it finished, which is a lower bound on what the subagent processed; a second version approximates the total by assuming that the context grew evenly over the subagent's calls. Episodes without recorded usage for the lead agent (\NLeadMissing in the main sample) are left out of the token comparisons. Finally,
\emph{search effort} counts the read-only actions of the lead (file reads, searches and read-only shell
commands) plus the tool calls of its search subagents. Steps and subagent tokens require the usage line,
which is present for \ShareSpawnUsage\% of hand-offs; comparisons in these currencies use the
\RtwoN episodes whose hand-offs all carry it.

\subsection{The ladder in the field}

In the field the three conditions $Y > V(1)$, $Y > V(n_B)$ and $Y > T(n_B)$ become a negative delegation coefficient
in \cref{eq:main}, the same coefficient among episodes in the same budget bin, and $D > S(n_B)$ in \cref{eq:rung3}.

\paragraph{First rung.} The first rung compares delegated and solo episodes with a linear probability model,
\begin{equation}
  y_{e} = \beta\, \mathrm{Delegated}_{e} + \gamma \log(1 + \mathrm{PromptLength}_{e})
         + \alpha_{d} + \tau_{m} + \kappa_{\iota(e)} + \lambda_{\ell(e)} + \pi_{p(e)} + \mu_{\mathrm{mode}(e)}
         + \nu_{\mathrm{model}(e)} + \varepsilon_{e},
  \label{eq:main}
\end{equation}
where $e$ indexes episodes, $\alpha_d$ are developer effects, $\tau_m$ calendar-month effects,
$\kappa_{\iota}$ effects for the intent of the request, $\lambda_{\ell}$ effects for the label of the
episode's own prompt (what the developer said about the previous hand-back), $\pi_p$ effects for the
episode's position in its session (1, 2, 3--4, 5--8, 9--16, 17 or later), $\mu$ effects for the permission
mode and $\nu$ effects for the model. All controls are fixed before the agent starts working. The label of the
episode's own prompt matters because agents delegate less right after a failure report (by \DelegAfterFailAbs percentage points, s.e.\ \DelegAfterFailSE) and failures persist, and position matters because agents
delegate most in a session's first episode (\DelegFirstEp\% against \DelegLaterEp\% later), where failure
reports are rarer (\FailFirstEp\% against \FailLaterEp\%). A second specification replaces developer and
month effects with session effects, so delegated and solo episodes are compared within the same working
session, codebase and task context. Standard errors are clustered by developer.

\paragraph{Decision point.} The agent decides during an episode whether to delegate, and it may do so after
discovering something about the request. The decision-point comparison therefore stacks, for each step $k$ of the
lead's work up to the sixteenth tool call, the episodes whose first hand-off came at step $k$ and every episode that
was still working alone at step $k$, including episodes that delegate at a later step. It adds fixed effects for the step and for bins of the lead's observed history up to that step: elapsed time, file reads, edits, shell commands and failed calls whose results had come back. Episodes that stay alone enter every step they reach, weighted so that each counts once in total;
an unweighted version gives \DecisionBunw points (s.e.\ \DecisionSEunw). A narrower version uses only the first tool call, at which every episode is still at risk and no history has accumulated.

\paragraph{Second rung.} The second rung adds fixed effects for up to twenty quantile bins of the episode's budget (fewer where values tie) to \cref{eq:main}, one currency at a time. The coefficient on delegation then compares a delegated episode with solo episodes in the same budget bin. The gradient of the outcome in the budget among solo episodes shows what a
lone agent buys by spending more.

\paragraph{Third rung.} The third rung works at the level of tasks. A task starts with an episode whose prompt
is not a failure report or a rejection and continues through the following episodes whose prompts are; each
episode is an attempt. The task succeeds at the first attempt whose hand-back is not followed by a failure report
or rejection. Under the strict endpoint, corrections also count as asking again, and success requires a next
prompt without any pushback. In the laboratory, pass@$n_B$ is the chance that at least one of $n_B$ independent
attempts at the same task is right. Turning that chance into a hand-back presumes a verifier that picks the right one. In the field the developer
is that verifier: after a failure, the developer says so and the agent tries again. The field counterpart of
pass@$k$ is therefore the \emph{retry curve} $S(k)$, the share of solo-led tasks done within $k$ attempts. To hold
the kind of task fixed, solo-led tasks are reweighted to the delegated tasks' mix of request intent, session
position and own-prompt label. The budget $n_B$ of a delegated attempt is its cost in units of a comparable solo
attempt, in each currency in turn. Let $K_i$ be the first attempt of task $i$ that succeeds ($K_i = \infty$ if none does), $\mathcal{S}$ the
solo-led and $\mathcal{D}$ the delegated tasks, and $w_i$ the ratio of the delegated to the solo-led share of
task $i$'s cell of intent, position and own-prompt label. Then
\begin{equation}
  S(k) = \frac{\sum_{i \in \mathcal{S}} w_i\, \mathbf{1}\{K_i \le k\}}{\sum_{i \in \mathcal{S}} w_i}, \qquad
  D = \frac{1}{|\mathcal{D}|} \sum_{j \in \mathcal{D}} \mathbf{1}\{K_j = 1\}, \qquad
  n_B^{c} = \exp\bigl(\hat{\beta}_{c}\bigr),
  \label{eq:rung3}
\end{equation}
where $\hat{\beta}_{c}$ is the delegation coefficient of \cref{eq:main} with the log of the budget in currency $c$
as the outcome (the log of one plus the amount for steps, tokens and the lead's cost). It is estimated on the
episodes whose hand-offs all report usage, and $n_B^{c}$ is an adjusted ratio of geometric means. Delegation reaches the third rung in currency
$c$ when $D > S(n_B^{c})$, with $S$ interpolated linearly between whole attempts. The break-even budget $k^{*}$
solves $S(k^{*}) = D$: delegation reaches the third rung only if a delegated attempt costs fewer than $k^{*}$ solo
attempts. When $n_B$ is at least two in time, steps and tokens, the
decisive comparison needs only $S(2)$, the chance that a lone agent asked at most twice succeeds. That comparison uses one set of task starts. For every start, the first two hand-backs are scored under both
endpoints, and the resolution rate of delegated first attempts is compared with that of solo-led starts allowed up
to two attempts, the solo starts reweighted as above. The same starts are also compared under shared caps on the summed elapsed time of the episodes, from 5 to 120 minutes. Intervals come from a bootstrap over developers that
redraws the reweighting in each replicate. The tasks also give the number of failure reports and rejections the developer had to write, which measures the corrective effort that the machine budget leaves out; counts of all pushback use the tasks defined under the strict endpoint.

\subsection{Recursion}

The recursion test follows each repository from the first session in which an agent edits a file that later
sessions load: instruction files, memory files, skills or subagent definitions. Only edits that were written count (an edit call that returned an error does not), and only files that the harness loads at startup. Shared files are the instruction files, the entry files of skills, command definitions and subagent definitions inside the project; the same kinds of file in a developer's home configuration are set aside. Sessions that start after the first such edit are the new generation, so the edited file is there to be loaded when they begin. The estimating equation follows
\cref{eq:main} at the episode level, with repository effects in place of the permission-mode and model effects and
an indicator for episodes in sessions that start after the first edit. A separate indicator absorbs later episodes of sessions that had started before the edit, including the editing session itself, whose agent already knows what it wrote. Repositories without such an edit, and treated repositories before
their edit, form the comparison. Memory files belong to one developer's project folder, so memory edits are
followed for each developer within a repository. The outcomes are failure reports, episode time and the lead agent's cost,
and, for each session's first episode, the amount of reading and whether the agent sends a scout: if notes
replace exploration, a new session should need less of both.

Two comparisons sharpen the test. A \emph{non-recursive control} repeats the design for edits to ordinary
documentation (\texttt{README} files and \texttt{docs/} pages), which agents write in the same way but later
sessions do not load. And the edit is classed as \emph{collective} when the first editing episode is one in which the agent worked with subagents and as \emph{single-agent} otherwise, the field counterpart of the contrast
between collective training and single-agent self-training.

\subsection{Threats to inference}

The agent decides when to delegate, so delegated episodes may differ from solo ones in ways the controls
miss. The design addresses this in four ways. The controls fix what was known before the episode: the
developer, the session, the kind of request, the developer's verdict on the previous hand-back, the
position in the session, the permission mode and the model. The session-effects specification compares
episodes within the same piece of work. The decision-point comparison fixes what the lead had seen and done when
it chose. And a sensitivity analysis asks how strong selection on unobservables would have to be, relative to
selection on the observed controls, to remove the gap \citep{oster2019unobservable}. Delegated episodes are also less often followed by another labeled prompt, so the verdict is missing more often; a trimming scenario shows how far that could move the gap \citep{lee2009training}. The observable selection runs in the
direction that would favor delegation in a raw comparison: agents delegate less right after a failure and
more at the start of a session, where failures are rarer. The controls absorb both patterns, and the gap
shrinks once they are added, which is the pattern the sensitivity analysis uses.

\section{Results}\label{sec:results}

\subsection{How agents delegate}

\begin{figure}[t]
  \centering
  \includegraphics[width=\linewidth]{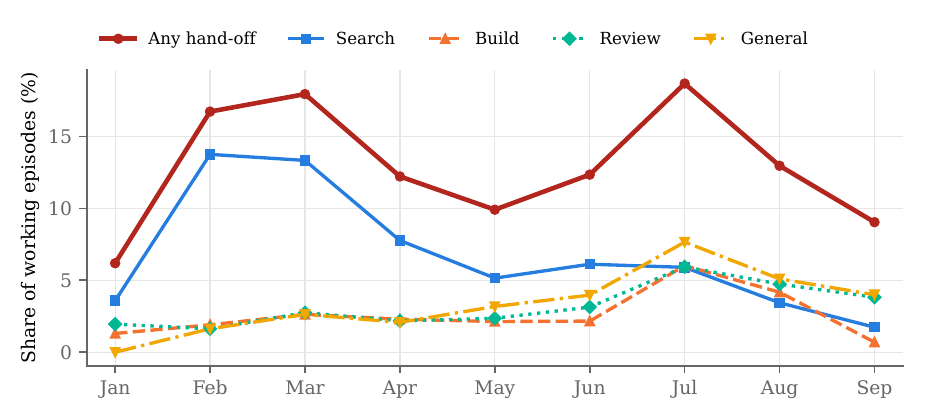}
  \caption{Share of working episodes (episodes with at least one tool result) that contain a hand-off, by
  month and by kind of hand-off. An episode can contain hand-offs of more than one kind. Months with fewer
  than 200 working episodes are omitted.}
  \label{fig:monthly}
\end{figure}

\Cref{fig:monthly} shows how often agents delegated in each month of the data, and \cref{tab:desc} compares
delegated and solo episodes. Delegation is routine: from February to August, roughly a tenth to a fifth of working episodes contain at least one hand-off. Search hand-offs are the most common kind through June; in July and August, general, review and build hand-offs are as common or more so.
\ShareSpawnParallel\% of hand-offs start in parallel with another, \ShareSpawnAsync\% run in the background,
and \ShareSpawnCustom\% go to a subagent type that the developer or a plugin defined rather than a built-in one.
A hand-off with a usage line ran for a median of \MedSubSeconds seconds, made \MedSubToolUses tool calls and
ended with \MedSubTokens thousand tokens in its context. Agents delegate early in their work: in
\DecisionShareImmediate\% of delegated episodes the first hand-off comes within the lead's first two tool calls.

Teams are expensive. A delegated episode runs for a median of \MedDurDeleg seconds against \MedDurSolo for a
solo episode, and the lead agent alone makes \MedToolsDeleg tool calls against \MedToolsSolo. Raw outcomes
favor delegation: \MeanFailDeleg\% of delegated episodes draw a failure report against \MeanFailSolo\% of solo
ones. The raw gap overstates the difference, because agents delegate most at the start of a session, where
failure reports are rarer, and least right after a failure report, which tends to be followed by another. The
analyses below hold these and the other pre-episode conditions fixed.

\begin{table}[t]
  \centering
  \caption{Delegated and solo episodes in the main sample. Failure report, failure or rejection and moving on
  describe the developer's next prompt. Tool calls are the lead agent's. The lead cost index weights the lead
  agent's tokens by relative list prices (fresh input 1, cache write 1.25, cache read 0.1, output 5); subagent
  costs are not included. The last two rows split the delegated episodes by whether any hand-off is a search
  hand-off.}
  \label{tab:desc}
  \small
  \begin{tabular}{lrrrrrrr}
\toprule
 & Episodes & Failure & Failure or & Moves & Median & Median & Median lead \\
 &  & report (\%) & rejection (\%) & on (\%) & minutes & tool calls & cost index (k) \\
\midrule
Solo & 39,431 & 9.2 & 11.4 & 44.2 & 2.2 & 6 & 128 \\
Delegated & 6,040 & 6.3 & 8.1 & 47.7 & 10.6 & 17 & 300 \\
Search hand-off & 3,840 & 7.3 & 9.0 & 45.7 & 8.4 & 15 & 220 \\
No search hand-off & 2,200 & 4.5 & 6.4 & 51.3 & 17.1 & 20 & 545 \\
\bottomrule
\end{tabular}

\end{table}

\subsection{First rung: delegated against solo episodes}

\Cref{tab:rung1} reports \cref{eq:main}. With developer effects alone (column 1), the delegation coefficient
is \RoneBraw percentage points. Adding the pre-episode controls shrinks it to \RoneBfull points (column 2),
\RoneRelfull\% of the sample mean of \RoneMeanFail\%. Within the same session it is \RoneBsess points (column 3).
Failure reports and rejections together fall by \RoneBnegfullAbs points (column 4) and by \RoneBnegsessAbs
points within session (column 5). Column 6 turns to acceptance without pushback, taken up in \cref{sec:h3}. H1 holds.

The gap survives a comparison at the moment of choice. An agent might discover during an episode that a request
splits well into parts, delegate, and do well for that reason. The decision-point comparison sets each first
hand-off against every episode that was still working alone at the same step, including episodes that delegate
later, with fixed effects for the step and for bins of the lead's observed history so far. Against these, delegation lowers
failure reports by \DecisionBAbs points (s.e.\ \DecisionSE; \DecisionN first hand-offs), and by \DecisionBsessAbs
points within session (s.e.\ \DecisionSEsess). At the lead's very first tool call, where every episode is still at risk and nothing has yet been discovered, the \DecisionFirstN episodes that delegate at once draw \DecisionFirstBAbs
points fewer failure reports than all the others (s.e.\ \DecisionFirstSE).

Three further checks address the outcome. First, the audit shows no sign that the labels err differently
after delegated and solo episodes. \AuditPrecDeleg\% of the labeled failure reports after delegated episodes
and \AuditPrecSolo\% after solo episodes were coded as reporting a failure. The raw failure rate implied by the
audit codes, reweighted to each population, is \AuditImpliedGapAbs points lower after delegation, against
\AuditLabelGapAbs points by the labels; the small sample leaves a wide interval (\AuditImpliedGapLo to
\AuditImpliedGapHi), and treating unclear codes as failures or dropping them gives \AuditImpliedGapYes and
\AuditImpliedGapDrop points. Corrections hide failures less often after delegated episodes
(\AuditCorrFailedDeleg\% against \AuditCorrFailedSolo\%), so counting them would not erase the gap. Second, the
phrase measure, which uses no model labels, falls by \RoneTextBAbs points (s.e.\ \RoneTextSE) from a mean of
\RoneTextMean\%. Third, delegated episodes are less often followed by another labeled prompt (\FollowB points,
s.e.\ \FollowSE), so the verdict is missing more often. As a trimming scenario, if delegation only ever removed follow-ups (monotone selection) and the two groups were otherwise comparable, trimming the solo episodes by the raw excess follow-up rate would place the raw gap between \LeeLoRaw and \LeeHiRaw points. The range reaches zero only if about two thirds of the trimmed solo episodes had been failures, and its upper end assumes that all of them were. Trimming by the
smaller, adjusted difference gives \LeeLo to \LeeHi points (\cref{app:flow}). Neither range is a confidence
interval.

The gap does not grow with the size of the team: \RoneDosekOneAbs points with one hand-off, \RoneDosekTwoThreeAbs
with two or three and \RoneDosekFourAbs with four or more. The mechanical outcomes do not move: among episodes
that run tests, the last test run fails about as often with delegation as without (\RoneTestB points, s.e.\
\RoneTestSE, mean \RoneTestMean\%), and so does the last tool result of the episode (\RoneErrB points, s.e.\ \RoneErrSE).
The fall is in the failures the developer reports, not in those that the agent's own tests and tool calls record.

\begin{table}[t]
  \centering
  \caption{First rung: delegated against solo episodes. Linear probability models of the developer's next
  prompt; coefficients and standard errors in percentage points, clustered by developer. ``Full'' fixed
  effects: developer, month, request intent, label of the episode's own prompt, position in the session,
  permission mode and model; ``Session'': session, intent, own-prompt label, position and permission mode.
  All columns control for log prompt length except column 1.
  $^{*}p<0.05$, $^{**}p<0.01$, $^{***}p<0.001$.}
  \label{tab:rung1}
  \footnotesize
  \setlength{\tabcolsep}{4pt}
  \begin{tabular}{lcccccc}
\toprule
 & (1) & (2) & (3) & (4) & (5) & (6) \\
Outcome (next prompt) & Failure report & Failure report & Failure report & Failure or rejection & Failure or rejection & Moves on \\
\midrule
Delegated (pp) & $-2.93^{***}$ & $-1.79^{***}$ & $-1.39^{***}$ & $-2.20^{***}$ & $-1.84^{***}$ & $1.73$ \\
 & $(0.40)$ & $(0.34)$ & $(0.38)$ & $(0.38)$ & $(0.40)$ & $(0.94)$ \\
Mean of outcome (\%) & 8.8 & 8.8 & 8.8 & 11.0 & 11.0 & 44.6 \\
Episodes & 45,471 & 45,471 & 45,471 & 45,471 & 45,471 & 45,471 \\
Fixed effects & Developer & Full & Session & Full & Session & Full \\
\bottomrule
\end{tabular}

\end{table}

\subsection{Detection, not direction}\label{sec:h3}

The two accounts part on what else delegation changes. Relative to their means, delegation changes failure reports by
\RelFail\% (95\% interval \RelFailLo\% to \RelFailHi\%). Corrections and redirections, the verdicts through which
the developer steers the work, change by \RelCorrect\% (\RelCorrectLo\% to \RelCorrectHi\%): the interval rules out
a fall of more than about three percent. The share of hand-backs that the developer accepts without any pushback
changes by \RelMove\% (\RelMoveLo\% to \RelMoveHi\%). Fewer hand-backs draw a failure report, and large declines in
corrections are unlikely: the person's direction does not detectably fall.

Two checks are consistent with a fall in failures and not only in their reporting. If developers simply checked delegated
work less carefully, the failures they missed would tend to surface in the following prompts. Among the \LaterAnyN episodes whose next three prompts all carry a label, failure reports over those prompts are also lower after a delegated episode, by \LaterAnyBAbs points (s.e.\ \LaterAnySE, mean
\LaterAnyMean\%). When the next prompt reports no failure, the two after it report fewer failures as well
(\LaterCondB points, s.e.\ \LaterCondSE). The audit points the same way: corrections that follow delegated
episodes contain a failure less often than corrections that follow solo episodes (\AuditCorrFailedDeleg\% against
\AuditCorrFailedSolo\%), which speaks against failures being relabeled as corrections.

Why does direction not fall? One possibility is that the developer's stated requirements get lost on the way from
the lead to the subagents, whose fresh contexts hold only the lead's briefs. If so, delegated episodes whose briefs
carry more of the developer's words should draw fewer corrections. Among the \CarryN delegated episodes whose
opening prompt contains at least five content words, the briefs carry a median \CarryMedian\% of them (content words in the first 300 characters of the prompt, matched against the first 600 characters of each brief). Episodes whose
briefs carry more than the median draw failure reports at a similar rate (\CarryFail points, s.e.\ \CarryFailSE)
and, if anything, more corrections (\CarryCorrect points, s.e.\ \CarryCorrectSE), with brief length held fixed.
This test gives no sign that the remaining corrections come from stated requirements that failed to travel; they are consistent with criteria the person had not yet stated. Both parts of H3 hold as Account B predicts.

\subsection{Second rung: delegated against solo episodes in the same budget bin}

\Cref{tab:rung2} adds fixed effects for up to twenty bins of the episode's budget. Over all episodes, matching on elapsed time leaves a gap of \RtwoTimeallAnyAbs points (s.e.\ \RtwoTimeallAnySE). In the \RtwoN episodes whose
hand-offs all report usage, the gap is \RtwoNoneAnyAbs points without budget matching, \RtwoTimeAnyAbs points within bins of time, \RtwoStepsAnyAbs points within bins of agent steps, and \RtwoTokloAnyAbs and \RtwoTokhiAnyAbs points within bins of tokens under the lower-bound and the even-growth accounting of subagent tokens. Holding the amount of reading fixed (the
lead's reads plus the tool calls of its scouts) gives \RtwoSearchAnyAbs points. Delegated episodes draw fewer failure reports than solo episodes in the same budget bin.

These comparisons hold realized expenditure within bins, and they show that the gap is not a by-product of delegated
episodes simply running longer. Among
solo episodes, spending more goes with no fewer failure reports: the gradient in log time is \SoloGradTime points
(s.e.\ \SoloGradTimeSE), in log steps \SoloGradSteps (s.e.\ \SoloGradStepsSE) and in log tokens \SoloGradToklo (s.e.\
\SoloGradTokloSE). A lone agent observed spending as much as a team therefore does no better. By this observational standard,
delegation reaches the second rung (H2).

\begin{table}[t]
  \centering
  \caption{Second rung: delegated against solo episodes in the same budget bin. The first row repeats the full specification of \cref{tab:rung1}, column 2, on the usage subsample without budget matching; each further row adds fixed effects for up to 20 quantile bins of the named budget (fewer for steps and search effort, where values tie). The third row uses all \RoneN episodes; the other rows use the \RtwoN episodes whose hand-offs all report usage, and the token rows the \RtwoNTok of them with recorded lead usage. ``Any hand-off'' comes from a separate regression. Coefficients and standard errors in percentage points; ``Search'' and ``Other'' enter jointly.
  $^{*}p<0.05$, $^{**}p<0.01$, $^{***}p<0.001$.}
  \label{tab:rung2}
  \small
  \begin{tabular}{lccc}
\toprule
Budget held equal & Any hand-off & Search hand-off & Other hand-off \\
\midrule
No budget matching & $-1.86^{***}$ $(0.49)$ & $-1.76^{*}$ $(0.71)$ & $-1.74^{**}$ $(0.63)$ \\
Elapsed time & $-2.43^{***}$ $(0.51)$ & $-2.28^{**}$ $(0.72)$ & $-2.24^{***}$ $(0.64)$ \\
Elapsed time, all episodes & $-2.25^{***}$ $(0.41)$ & $-2.03^{***}$ $(0.53)$ & $-1.73^{***}$ $(0.44)$ \\
Agent steps (tool calls) & $-1.68^{**}$ $(0.59)$ & $-1.62^{*}$ $(0.77)$ & $-1.55^{*}$ $(0.70)$ \\
Tokens (subagent context) & $-2.13^{***}$ $(0.50)$ & $-1.96^{**}$ $(0.70)$ & $-2.08^{**}$ $(0.66)$ \\
Tokens (subagent processing, approx.) & $-2.31^{***}$ $(0.55)$ & $-2.20^{**}$ $(0.75)$ & $-2.15^{**}$ $(0.69)$ \\
Search effort (reads by lead and scouts) & $-1.79^{**}$ $(0.57)$ & $-1.76$ $(0.93)$ & $-1.66^{**}$ $(0.64)$ \\
\bottomrule
\end{tabular}

\end{table}

\subsection{Third rung: against a lone agent asked again}

The third rung compares a delegated attempt with a lone agent that the developer asks again. A lone agent improves
fast when it is asked again: reweighted to the requests on which agents delegate, solo-led tasks are done within one
attempt \RthreeSOne\% of the time, within two \RthreeSTwo\% and within three \RthreeSThree\%. This retry curve is
the field counterpart of pass@$k$, with the developer as the verifier and the developer's message as the
information that the second attempt adds.

A delegated attempt costs more than one solo attempt in time, steps and tokens. Estimated with \cref{eq:main} on the episodes whose hand-offs all report usage, it takes
\PremiumTime times the time of a comparable solo episode (95\% lower bound \PremiumTimeLo) and \PremiumSteps times the
agent steps (\PremiumStepsLo). It uses \PremiumToklo times the tokens with the lower accounting of subagent tokens
(\PremiumTokloLo), and even the lead agent's own cost, which leaves the subagents out, is \PremiumLead times as high
(\PremiumLeadLo). On the retry curve, a delegated attempt breaks even at \RthreeBreakEven solo attempts (the break-even budget $k^{*}$ of \cref{eq:rung3}) and reaches the third rung only below that; every lower bound lies above it.

\begin{figure}[t]
  \centering
  \includegraphics[width=\linewidth]{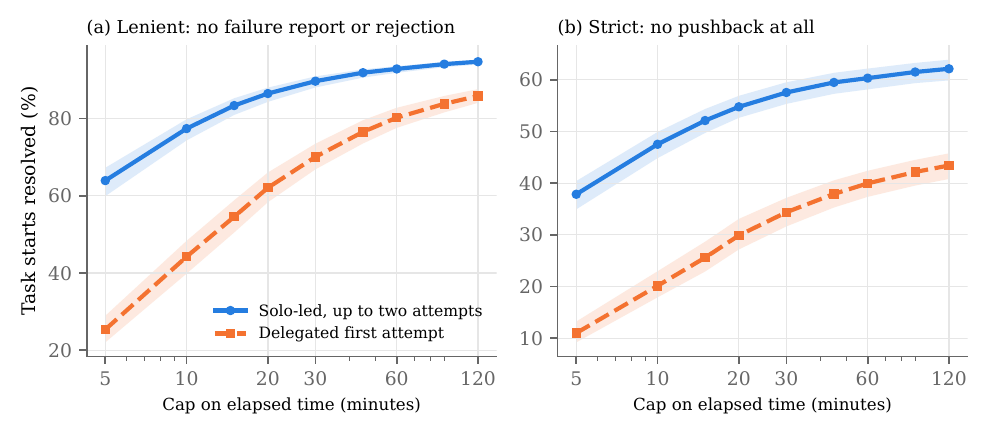}
  \caption{The third rung on common task starts (\CommonN starts, \CommonNDeleg delegated). For each cap on the summed elapsed time of the episodes, the share of starts with a qualifying hand-back within the cap: a delegated
  first attempt (dashed) and a solo-led start allowed up to two attempts (solid), the solo starts reweighted to the
  delegated starts' mix of intent, position and own-prompt label. (a) A hand-back qualifies when the next message is
  neither a failure report nor a rejection; (b) when it contains no pushback at all. Bands are 95\% intervals from a
  bootstrap over developers.}
  \label{fig:curves}
\end{figure}

The decisive comparison uses the same task starts under both endpoints. \Cref{fig:curves} and the numbers below use the
\CommonN task starts, \CommonNDeleg of them delegated, and score each start's first two hand-backs. A delegated
first attempt avoids a failure report or rejection \CommonLenDOne\% of the time; a solo-led start allowed up to two
attempts does so \CommonLenSTwo\% of the time, a difference of \CommonLenMargin points (95\% interval
\CommonLenMarginLo to \CommonLenMarginHi, from a bootstrap over developers that redraws the reweighting). Under the
strict endpoint, which counts any pushback against a hand-back, the figures are \CommonStrDOne\% and
\CommonStrSTwo\%, a difference of \CommonStrMargin points (\CommonStrMarginLo to \CommonStrMarginHi). A solo first
attempt reaches the strict endpoint \CommonStrSOne\% of the time, close to the delegated rate, so on this endpoint
the team buys little even before the lone agent is asked again. Measured
against the logged time itself, the ordering holds at every tested cap on the summed episode time: within 30 minutes,
\CommonLenCapD\% of delegated first attempts and \CommonLenCapS\% of solo-led starts reach a lenient resolution
(difference \CommonLenCapMarginLo to \CommonLenCapMarginHi), and \CommonStrCapD\% and \CommonStrCapS\% a strict one.
The result does not rest on second attempts that delegate. Among solo-led starts that are asked again, the second attempt delegates in \CommonLenSecondDeleg\% of the cases under the lenient endpoint and \CommonStrSecondDeleg\% under the strict one. Counting a second attempt only when it stayed solo leaves the solo-led resolution rates at \CommonLenSTwoSolo\% and \CommonStrSTwoSolo\%, still above the delegated first attempts (differences of \CommonLenMarginSolo and \CommonStrMarginSolo points).
On average, delegated attempts fall short of the interactive retry, as Account B predicts (H4).

What the team does buy is visible in the developer's messages. With task-level controls, a task led by a delegated
attempt draws \RthreeFailOnlyBAbs fewer failure reports (s.e.\ \RthreeFailOnlyBSE), one fewer for every
\RthreeFailOnlyPer tasks, and \RthreeRejOnlyBAbs fewer rejections (s.e.\ \RthreeRejOnlyBSE). Counting all pushback, corrections included, on the \RthreeStrictNChains tasks defined under the strict endpoint, the difference vanishes (\RthreeStrictReportsB messages per task, s.e.\
\RthreeStrictReportsBSE). Asking a lone agent again is cheaper in time, steps and tokens; what a team saves is a
small number of the developer's failure reports.

\begin{figure}[t]
  \centering
  \includegraphics[width=\linewidth]{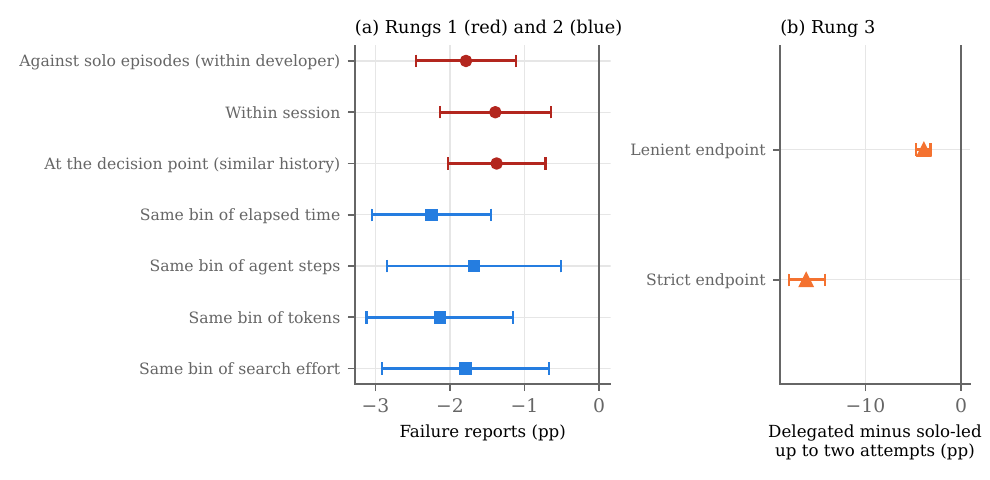}
  \caption{The equal-budget ladder in the field. (a) Change in the chance of a failure report from delegating
  (percentage points, 95\% confidence intervals). Red circles show rung 1: against comparable solo episodes, within session and at
  the decision point. Blue squares show rung 2: within bins of elapsed time (all episodes), steps, tokens (lower-bound accounting) and search effort. (b) Rung 3 (orange triangles): on common
  task starts, the resolution rate of a delegated first attempt minus that of a solo-led start allowed up to two
  attempts, under the lenient and the strict endpoint (95\% bootstrap intervals). Panels use different outcomes and
  scales.}
  \label{fig:ladder}
\end{figure}

\Cref{fig:ladder} gathers the three rungs. Delegation clears the first (against one attempt; red in panel a) and the second (within bins of realized expenditure; blue in panel a); on average it falls short of the third (panel b), which in the field is the interactive retry
rather than the laboratory's pass@$n_B$.

\subsection{Where delegation pays}

\Cref{tab:roles} splits delegation by the kind of hand-off. Search hand-offs lower failure reports by
\RoleSearchBfullAbs points (s.e.\ \RoleSearchSEfull), and by \RoleSearchBsessAbs points within session. The
coefficients on build (\RoleBuildBfull, s.e.\ \RoleBuildSEfull), review (\RoleReviewBfull, s.e.\
\RoleReviewSEfull) and general hand-offs (\RoleGeneralBfull, s.e.\ \RoleGeneralSEfull) are less precisely
estimated. About a third of the episodes with non-search hand-offs contain several kinds at once, as in workflows that plan, implement and review with separate subagents. Pooled into one indicator in a separate regression, non-search hand-offs lower failure reports by \RoleNonsearchBAbs points (s.e.\ \RoleNonsearchSE). A further regression finds no detectable difference: episodes whose hand-offs are
all searches differ from episodes whose hand-offs are all of other kinds by \RoleDiff points (s.e.\
\RoleDiffSE), and by \RoleDiffsess points within session (s.e.\ \RoleDiffsessSE). There is no detectable difference between sending an
agent to read for the lead and sending it to build or review. Nor does the gap detectably depend on the size of the codebase:
in repositories with more than the median of lifetime net lines added, delegation lowers failure reports by \SizeInterAbs points more than in
smaller ones (s.e.\ \SizeInterSE), a difference that cannot be distinguished from zero.

Where in a session delegation pays is sharper. In a session's first two episodes, delegation does not change
failure reports (\TimeEarly points, s.e.\ \TimeEarlySE). From the third episode on, it lowers them by
\TimeInterAbs points more (s.e.\ \TimeInterSE), and the pattern holds within session (\TimeIntersess, s.e.\
\TimeIntersessSE) and for search and other hand-offs alike (later in the session \TimeSearchLate and
\TimeOtherLate points; early \TimeSearchEarly and \TimeOtherEarly). Account A predicted that the gain would
follow the lead's context load, and a direct test does not support it. Adding an interaction with whether the lead's
first model call carries more than the median of \MedCtxStart thousand tokens leaves the position interaction at
\TimeJointLate points (s.e.\ \TimeJointLateSE) and gives the load interaction \TimeJointLoad points (s.e.\
\TimeJointLoadSE). Among later episodes alone, load makes no difference (\TimeLateLoad points, s.e.\
\TimeLateLoadSE). Account B predicted that it would follow what the person has conveyed. How much the developer has said is measured by the log of the cumulative length of the developer's prompts so far in the session. Entered together, its interaction with delegation is \InfoWords points (s.e.\
\InfoWordsSE), against \InfoCtx for the lead's context tokens (s.e.\ \InfoCtxSE) and \InfoTools for the lead's
earlier tool calls (s.e.\ \InfoToolsSE). Within session this interaction is \InfoWordssess (s.e.\ \InfoWordssessSE). None of these estimates can be distinguished from zero, and the cumulative length and the session's progress move together (correlation \WordsPosCorr), so the data do not separate what the developer has said from how far the session has come. Nor does the kind of request
explain the pattern. Requests that revise existing work (debugging, refactoring, testing) show no gain early in a
session (\TimeClsReviseEarly points, s.e.\ \TimeClsReviseEarlySE) and a larger one later (interaction
\TimeClsReviseInter, s.e.\ \TimeClsReviseInterSE). Other requests show the same shape (\TimeClsOtherEarly and
\TimeClsOtherInter). For requests that start a new deliverable, the gain does not differ between the stages (\TimeClsNewEarly points early, s.e.\ \TimeClsNewEarlySE; interaction \TimeClsNewInter, s.e.\ \TimeClsNewInterSE). Delegation pays in the follow-on work of a session and shows no detectable gain in its opening requests. Account A's predictions for H5 (kind of hand-off, codebase size, context load) are not borne out, and Account B's prediction that the gain grows with what the person has said cannot be told apart from the progress of the session.

\begin{table}[t]
  \centering
  \caption{Kinds of hand-off. Indicators for each kind of hand-off enter jointly; an episode can contain several
  kinds. Coefficients and standard errors in percentage points, clustered by developer. Fixed effects as in
  \cref{tab:rung1}. $^{*}p<0.05$, $^{**}p<0.01$, $^{***}p<0.001$.}
  \label{tab:roles}
  \small
  \begin{tabular}{lccc}
\toprule
 & (1) & (2) & (3) \\
Outcome (next prompt) & Failure report & Failure report & Failure or rejection \\
\midrule
Search hand-off (pp) & $-1.66^{**}$ & $-1.69^{**}$ & $-2.21^{***}$ \\
 & $(0.51)$ & $(0.56)$ & $(0.53)$ \\
Build hand-off (pp) & $-0.50$ & $0.24$ & $-0.02$ \\
 & $(0.86)$ & $(0.81)$ & $(1.04)$ \\
Review hand-off (pp) & $-0.63$ & $-0.11$ & $-0.79$ \\
 & $(0.77)$ & $(0.83)$ & $(0.89)$ \\
General hand-off (pp) & $-0.73$ & $-0.60$ & $-0.98$ \\
 & $(0.70)$ & $(0.80)$ & $(0.82)$ \\
Mean of outcome (\%) & 8.8 & 8.8 & 11.0 \\
Episodes & 45,471 & 45,471 & 45,471 \\
Fixed effects & Full & Session & Full \\
\bottomrule
\end{tabular}

\end{table}

\subsection{Recursion: do agent-written notes lift later sessions?}

Agents edit the files later sessions load in many repositories. The data contain \NArtifactEdits such edits that were written in Claude Code sessions: \NEditInstr to \texttt{CLAUDE.md} instruction files, \NEditMemory to memory files,
\NEditSkill to skills and \NEditAgentdef to subagent definitions, alongside \NEditDoc edits to ordinary
documentation and \NEditInstrOther to instruction files written for other tools. In most cases the developer's prompt neither names the file nor asks the agent to remember something, as detected by a keyword match: it does so for \ShareAskedInstr\% of
instruction-file edits and \ShareAskedMemory\% of memory edits. A substantial share come out of team work:
\ShareTeamInstr\% of instruction-file edits and \ShareTeamAgentdef\% of subagent definitions are written in
episodes in which the agent delegated.

\begin{figure}[t]
  \centering
  \includegraphics[width=\linewidth]{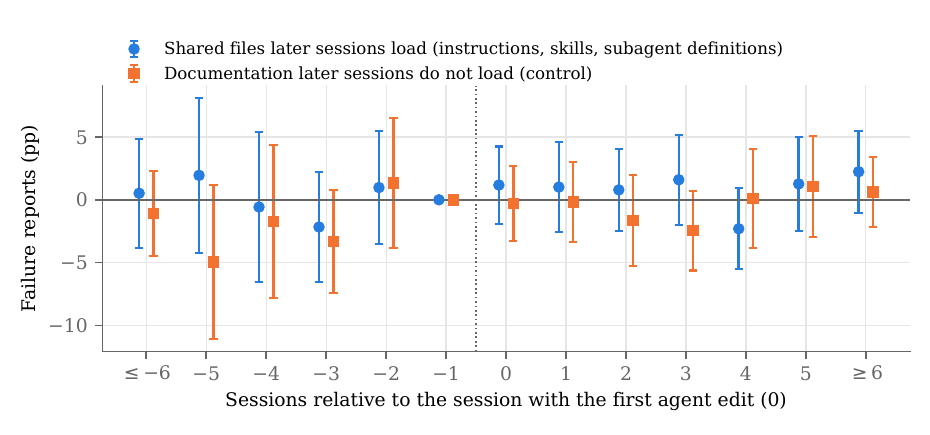}
  \caption{Failure reports in sessions before and after the first agent edit of a shared file that later sessions
  load (instruction files, skills and subagent definitions; circles) and of documentation they do not load
  (squares), relative to the session before the edit. Session 0 contains the edit, and the dotted line marks its start. Repository, developer, month, intent, own-prompt label and position effects;
  95\% confidence intervals clustered by repository.}
  \label{fig:event}
\end{figure}

\Cref{tab:recursion} reports the recursion test. After the first agent edit of a \texttt{CLAUDE.md} file in a
repository, later sessions draw no fewer failure reports. The estimate is positive (\RecInstrFail points, s.e.\
\RecInstrFailSE; \RecInstrFailTr, s.e.\ \RecInstrFailTrSE, among the \RecInstrBoth repositories observed both
before and after the edit), and time and cost do not change detectably. The estimates for skills and subagent
definitions (\RecSkillFail, s.e.\ \RecSkillFailSE) and for any file that later sessions load, with each
developer's exposure built from the shared files of the repository and the developer's own memory (\RecAutoFail,
s.e.\ \RecAutoFailSE), show no reduction either. Nor does the estimate for documentation that later sessions do not load,
the non-recursive control (\RecDocFail, s.e.\ \RecDocFailSE), so the rise after instruction-file edits is not
specific to files that sessions load. Memory, followed for each developer within a repository, is the exception in time rather than in results. After a developer's first memory edit, failure reports do not change (\RecMemoryFail
points, s.e.\ \RecMemoryFailSE), but later episodes run longer (\RecMemoryDur log points, s.e.\ \RecMemoryDurSE)
and the estimate for the lead agent's cost is positive too (\RecMemoryCost log points, s.e.\ \RecMemoryCostSE). By the yardstick's own standard, equal results in more time are a step down, not up. Edits whose first editing episode involved subagents
are followed by \RecAutoFailTeam points (s.e.\ \RecAutoFailTeamSE) and single-agent edits by \RecAutoFailSolo
(s.e.\ \RecAutoFailSoloSE); the difference between the two is \RecAutoFailTeamDiff points (s.e.\
\RecAutoFailTeamDiffSE). \Cref{fig:event} traces
failure reports session by session around the first edit; there is no detectable break where the new generation begins.
The estimates rule out a large average reduction in reported failures after a recorded edit; they are averages
over files of very different content. Controlled evaluations of repository context files for coding agents find the
same: such files do not generally raise task success and add more than a fifth to inference cost
\citep{gloaguen2026evaluating}. Splitting the shared files by who asked for them sharpens the picture. In the \NoteNSelf repositories whose first editing session contains no such request, later sessions draw more failure reports (\NoteSelf points, s.e.\ \NoteSelfSE); in the \NoteNAsked repositories where a prompt asked for the edit, they do not (\NoteAsked points, s.e.\ \NoteAskedSE). The difference between the two
is \NoteDiff points (s.e.\ \NoteDiffSE). Notes written with no detected request show no sign of lifting the
next generation, which is what Account B allows and Account A does not (H6).

The notes do change how the next session starts. After the first instruction-file edit, the first episode of a session sends scouts less often (\RecInstrScout points, s.e.\ \RecInstrScoutSE) and tends to read more (\RecInstrReads log points, s.e.\ \RecInstrReadsSE). The organization of the next generation shifts; failure reports do not fall. In the laboratory, a
self-written organization prompt changed how a group worked at test time, and trained generations were released
only when they beat their parent on fresh problems. The field notes resemble the first and pass no test like the
second.

\begin{table}[t]
  \centering
  \caption{Recursion: sessions that start after the first agent edit of a file that later sessions load, against
  sessions before it and sessions in other units. The unit is the repository, except for memory, which belongs to one developer's project folder and is followed for each identified developer within a repository, and for the pooled fourth row, where each developer's exposure starts with the first shared file edited in the repository or the developer's
  own first memory edit. ``Both sides'': units with main-sample episodes before and after the edit; the column
  ``Failure, treated units only'' uses only those. Episode-level outcomes
  (failure report, log time, log lead cost) include repository, developer, month, intent, own-prompt label and
  position effects and an indicator for later episodes of sessions that had started before the edit; first-episode outcomes (log reads,
  any search hand-off) include repository, developer, month and intent effects. All models control for log prompt
  length. Log outcomes are in log points $\times 100$. Standard errors clustered by repository in parentheses.}
  \label{tab:recursion}
  \footnotesize
  \setlength{\tabcolsep}{3.5pt}
  \resizebox{\linewidth}{!}{\begin{tabular}{lrrcccccc}
\toprule
 & Units & Both & Failure & Failure, treated & Episode & Lead cost & First-episode & First-episode \\
First agent edit of & treated & sides & report (pp) & units only (pp) & time (log pts) & (log pts) & reads (log pts) & scouting (pp) \\
\midrule
\texttt{CLAUDE.md} instructions & 194 & 137 & $1.5$ $(0.7)$ & $1.5$ $(0.7)$ & $-2.0$ $(5.6)$ & $-2.0$ $(5.2)$ & $11.8$ $(6.1)$ & $-4.9$ $(2.1)$ \\
Memory (developer in repository) & 213 & 159 & $0.0$ $(0.5)$ & $-0.1$ $(0.5)$ & $14.8$ $(6.3)$ & $9.0$ $(5.0)$ & $4.2$ $(5.2)$ & $1.1$ $(1.8)$ \\
Skills and subagent definitions & 59 & 45 & $0.1$ $(0.9)$ & $0.7$ $(0.9)$ & $12.6$ $(7.3)$ & $11.4$ $(14.4)$ & $2.1$ $(6.7)$ & $3.7$ $(2.5)$ \\
Any file later sessions load & 351 & 213 & $0.8$ $(0.6)$ & $0.8$ $(0.6)$ & $7.5$ $(4.9)$ & $5.3$ $(5.2)$ & $9.9$ $(5.6)$ & $-1.8$ $(1.9)$ \\
Documentation (not loaded; control) & 325 & 214 & $0.8$ $(0.8)$ & $0.9$ $(0.8)$ & $1.8$ $(5.7)$ & $5.3$ $(6.5)$ & $5.7$ $(5.7)$ & $0.1$ $(1.6)$ \\
\bottomrule
\end{tabular}
}
\end{table}

\subsection{Robustness}

\Cref{tab:robust} varies the sample and specification of \cref{eq:main}. The gap is \RobLaterAbs points without
each session's first episode and \RobEarlyAbs points in January to June, before background hand-offs became the majority. It is
\RobEditAbs points among episodes with a file-edit call, \RobCleanAbs points when the previous hand-back was accepted
without pushback, and \RobMixersAbs points among developers who delegate in between 5\% and 95\% of their
episodes. Clustering by repository leaves the standard error almost unchanged, and controlling for delegation in
the previous episode leaves the gap at \RobPrevAbs points. For selection on unobserved features to remove the gap,
it would have to be \OsterDelta times as strong as selection on the observed controls, with the conventional bound
of 1.3 times the controlled $R^2$ \citep{oster2019unobservable}.

\begin{table}[t]
  \centering
  \caption{Robustness of the first-rung gap. Each row re-estimates \cref{tab:rung1}, column 2, on the named
  sample or with the named change. Coefficients and standard errors in percentage points.
  $^{*}p<0.05$, $^{**}p<0.01$, $^{***}p<0.001$.}
  \label{tab:robust}
  \small
  \begin{tabular}{lccr}
\toprule
Sample or specification & Delegated (pp) & Mean (\%) & Episodes \\
\midrule
Excluding first episodes & $-2.09^{***}$ $(0.38)$ & 9.0 & 40,221 \\
January--June only & $-1.84^{***}$ $(0.41)$ & 9.8 & 36,913 \\
Episodes with a file-edit call & $-1.67^{**}$ $(0.51)$ & 9.9 & 23,535 \\
Previous hand-back accepted & $-2.18^{***}$ $(0.48)$ & 7.3 & 17,161 \\
Developers who delegate in 5--95\% of episodes & $-1.89^{***}$ $(0.34)$ & 8.8 & 38,982 \\
Clustered by repository & $-1.79^{***}$ $(0.37)$ & 8.8 & 45,471 \\
Controlling for delegation in the previous episode & $-2.07^{***}$ $(0.37)$ & 9.0 & 40,221 \\
\bottomrule
\end{tabular}

\end{table}

\section{Discussion}\label{sec:discussion}

\subsection{What the field adds to Recursive Collective Intelligence}

The RCI framework makes three claims that can be checked outside the laboratory: a team deserves credit only
against the same agents working apart at equal cost, interaction pays when it moves information no single agent
holds, and a team's own output can lift its next generation without a teacher. The field evidence supports
the first, shows where the second has to be extended, and does not show the third.

The equal-budget comparison changes what counts as a team's success. A comparison of delegated with solo episodes
of the same developer, without the yardstick, would credit teams with a cut in failure reports of \RoneRelraw\% of their mean rate. The
pre-episode controls, the comparison at the decision point and the comparisons within budget bins leave a smaller but stable gap, so teams do beat a lone agent that does the work once. The top rung then shows how small that gap is
relative to its cost. A delegated attempt costs between two and six solo attempts in time, steps and tokens, and a lone agent
that the developer asks a second time succeeds more often than the team did on its first try.

The information-structure condition explains the pattern once the person is counted as a member of the collective
(\cref{prop:boundary}).
In the laboratory, all the facts a task needs are held by the agents, and interaction pays when it moves facts split
among them. In delegated work, some of the criteria are held by the person: what the work is for, what counts as
done, what the developer would rather not have, and what the developer decides only on seeing a result. No agent
interaction can move criteria that have not been stated, and the evidence shows the consequences. The team lowers failure reports but does not detectably lower the developer's corrections, and passing more of the developer's stated words to the subagents does not change that. The pattern is consistent with corrections that carry criteria the developer had not stated. The gain shows no detectable dependence on the kind of hand-off, the size of the codebase or a full context, which would matter if the
binding information were dispersed in the system. And the person's next message, the channel through which unstated
criteria enter, makes a lone agent asked again the stronger use of the same budget. A collective of agents is only as intelligent as the information it
can reach, and in organizations part of that information sits with the people the agents serve.

The recursive part of RCI does not appear in the field, and the reason is the same. In the laboratory, a
self-written organization prompt changes how a group works at test time, and trained generations are released
only after they beat their parent on fresh problems, with every step compared at equal cost. The notes that agents
write for later sessions resemble the first and face nothing like the second. After a first instruction-file edit, sessions send fewer scouts and tend to read more by themselves. After a first memory edit they run longer. And after shared notes written with no request in the developer's prompts, which carry no new criteria from the person, they draw more failure reports, not fewer. RCI defines recursion by
the absence of a teacher. In the field, notes written without one show no sign of lifting the next generation, and
whether a teacher would make them pay is open.

\subsection{Implications for information systems research}

Delegation theory describes the delegator as appraising what the artifact returns \citep{baird2021next}, and
research on oversight of language models treats that appraisal as error detection \citep{fu2026knowing}. When
artifacts delegate to artifacts, the delegator's post-hand-back interventions split. The second layer of delegation takes over part of the detection: the person reports fewer failures. It takes over none of the direction that the data can detect, which
depends on the person's private information \citep{balakrishnan2026human} and on the person's adaptation of what
is asked \citep{jahani2026prompt}. Studies of triadic delegation show that an agentic artifact that delegates
changes what each human party does \citep{fechner2025triadic}. The evidence here specifies one such change for
delegation among artifacts: the person's interventions shift toward direction, because the artifacts' added
capability reaches the criteria in the system but not those the person has yet to state. Work on algorithms that
delegate to many humans already treats appraisal and coordination as distributed across parties
\citep{stelmaszak2025algorithms}; when the parties added are artifacts, what they can absorb is limited by the
criteria they can reach. A theory of artifact-to-artifact delegation should therefore distinguish the person's appraisal by
the information it draws on, not treat human oversight as one quantity that more capable artifacts reduce.

The result also speaks to how organizations account for AI work. Compute and waiting time are measured and billed;
the attention people spend steering AI work and asking again is not. Studies of AI in software work find that cheaper code production comes with more time spent on coordination and review, which may become the more important constraint \citep{song2026impact}. Inside the
agent, the same logic applies: the team's coordination cost is paid in tokens and time, and what it saves is a small
amount of the person's failure detection, while the person's corrections do not detectably fall.

Finally, agent-written instruction files and memories are a new kind of organizational memory
\citep{walsh1991organizational, levitt1988organizational}: written by machines, for machines, at a pace no human
documentation process matches. Organizations have always learned by selecting what to keep, and by keeping what
carries the knowledge of the people involved. Agent memory currently
keeps whatever the agents write. Controlled evaluations find that repository context files change how agents work
without raising their success \citep{gloaguen2026evaluating}, and in the field instruction-file edits change how sessions start and memory edits lengthen episodes, with no fewer failure reports in either case.

\subsection{Implications for practice}

Three design levers follow. First, harness designers and buyers can evaluate agent teams against the option that
users already have, asking a single agent again, at equal budget, and report the comparison in tokens and time
alongside failure reports. Second, the investment that the evidence favors is in the channels that carry the person's
criteria into the work (clear requests, questions back to the person, notes the person asks for), not only in more
agents. Harnesses can also reserve teams for the follow-on work of a session, where the gain appears, instead of
spawning them for opening requests. Third, harnesses can treat agent-written notes as candidates, not settled
memory, and test them: an edit to an instruction file or a memory could be kept only if later sessions that load it
do better than comparable sessions that do not. Whether such a gate pays is itself an empirical question.

\subsection{Limitations and future work}\label{sec:limitations}

The data come from developers who chose to record their sessions publicly, and they cover one family of coding
agents from \DataStart to \DataEnd. Repeating the field ladder with other harnesses, in other kinds of work, and in
settings where the person's information matters more or less than in software would show how far the pattern
travels. The agent, not a randomizer, decides when to delegate. The controls, the session comparison and the
decision-point comparison fix what was known when the agent chose, but a field experiment in which a harness
randomly enables subagents at eligible decision points would identify the gain without these assumptions, and a
harness maker could run one cheaply. Such an experiment could also record how long the developer spends inspecting
each hand-back, which would put a price on the verification effort that the third rung leaves as an open
parameter. Several links in the mechanism are inferred rather than observed. The content of subagents' reports was
not coded, so the claim that teams catch failures detectable from the system's information rests on which verdicts
change, not on what the subagents found; coding what each subagent found and whether the lead used it would test
that link directly. The developer's words and the progress of a session move together, and a design that varies
how much the person says while holding the stage of work fixed would separate them. The retry benchmark is a policy
with the person's feedback, and the data do not show which part of that feedback makes the second attempt succeed.
Realized time, steps and tokens reflect difficulty as well as choice, so the comparisons within budget bins do not say what a given task would gain from a larger budget; harness experiments that cap
or extend the budget would answer that. The outcome is the developer's verdict as labeled by the dataset's annotator, checked here by an audit, a phrase measure and test results. Detection and direction are readings of labeled failure reports and labeled corrections, and the correction label is a noisy measure of direction: the audit codes \AuditCorrRedirect\% of the labeled corrections as redirections of the work. A larger audit with more
coders and checks of code correctness against later fixes would tighten the link between reported failures
and real defects, and would capture the silent checking developers do and the defects they never notice. Subagent
token use is recorded only as the context size at the end of a hand-off, and the immediate result of a background hand-off carries none, so
the token comparisons rest on a subsample and an approximation; harnesses that log cumulative usage would allow
exact accounting. The rise in time after memory edits may also reflect the kinds of work that lead
developers to keep memory, and the comparison between notes with and without a detected request is too imprecise to say whether requested
notes help. Finally, the recursion test follows the
first recorded agent edit of loaded files in each repository; tests that track the content of each note, whether
later sessions read and act on it, and whether a gate on notes
changes results could find effects that a repository-level comparison averages away.

\section{Conclusion}\label{sec:conclusion}

Recursive Collective Intelligence asks whether a group of agents is smarter than its members working apart at
equal cost, and whether it can make its next generation smarter without a teacher. In real software work, a team of AI agents beats a lone agent that works once, even among episodes of similar budget: the person reports fewer failures. It does not detectably change how much the person must steer the work, and it does not beat a lone agent
that the person simply asks again. The notes agents leave for their successors with no detected request from the person do not make those successors better. What collective intelligence among agents takes over from human oversight is part of
detection, not direction: it stops at the criteria the person holds. Whether a team earns its keep depends on the price of the person's attention: at two to six times the machine cost of a solo attempt, it saves about one failure report in \RthreeFailOnlyPer tasks. The equal-budget
yardstick, with the person counted as a member of the collective and as its verifier, is how organizations can see
what agent teams add and what only the people who delegate to them can supply.

\bibliographystyle{plainnat}
\bibliography{references}

\clearpage
\appendix
\crefalias{section}{appendix}
\section{Proof of Proposition~\ref*{prop:boundary}}\label{app:proof}

$W$ is a measurable function with values in $\{0, 1\}$ and $\mathcal{A}$ is nonempty and finite. Write
$q(a \mid \cdot) = \Pr[W(a, s, r, \theta) = 1 \mid \cdot\,]$.

\emph{(i)} Given $(s, r)$, the hand-back $a_\pi$ depends only on the agents' randomness and is therefore independent
of $\theta$, so
$\Pr[W(a_\pi, s, r, \theta) = 1 \mid s, r] = \sum_{a \in \mathcal{A}} \Pr[a_\pi = a \mid s, r]\, q(a \mid s, r)
\le \max_{a \in \mathcal{A}} q(a \mid s, r)$. Taking expectations over $(s, r)$ gives $Y_\pi \le C$.

\emph{(ii)} For every $a$, $q(a \mid s, r) = \mathbb{E}[W(a, s, r, \theta) \mid s, r] \le
\mathbb{E}[\max_{a' \in \mathcal{A}} W(a', s, r, \theta) \mid s, r]$. Taking the maximum over $a$ and then
expectations gives $C \le C^{*}$. When $\theta$ is a function of $(s, r)$, $q(a \mid s, r) = W(a, s, r, \theta)$ for
every $a$, so $\max_{a} q(a \mid s, r) = \max_{a} W(a, s, r, \theta)$ and $C = C^{*}$.

\emph{(iii)} Let $U$ be the agents' randomness, with $U$ independent of $\theta$ given $(s, r)$ and $a_1$ a function
of $(s, r, U)$. Then $a_1$ is independent of $\theta$ given $(s, r)$, and $q(a \mid s, r, a_1) = q(a \mid s, r)$. By
the law of iterated expectations, for every $a$,
$q(a \mid s, r, a_1) = \mathbb{E}[q(a \mid s, r, a_1, m) \mid s, r, a_1] \le
\mathbb{E}[\max_{a' \in \mathcal{A}} q(a' \mid s, r, a_1, m) \mid s, r, a_1]$. Taking the maximum over $a$ and then
expectations gives $C \le C_m$. Equality holds exactly when, for almost every $(s, r, a_1)$, one hand-back attains
$\max_{a' \in \mathcal{A}} q(a' \mid s, r, a_1, m)$ for almost every $m$. For the retry, note that $m$ depends on $U$
only through $a_1$, so $U$ is independent of $(\theta, m)$ given $(s, r, a_1)$ and hence independent of $\theta$
given $(s, r, a_1, m)$. A lone agent that is asked again ends with $a_1$ if the person accepts it, which $m$
records, and with a second attempt otherwise. This final hand-back is a function of $(s, r, a_1, m)$ and of
randomness that is independent of $\theta$ given them, so the argument of part (i), applied conditionally on
$(s, r, a_1, m)$, bounds its accuracy by $C_m$. \qed

\section{Hand-off Roles and the Phrase Outcome}\label{app:roles}

\paragraph{Roles.} Each hand-off is classed from the subagent type the lead requested and, for
general-purpose types, from the task the lead wrote. The rules are applied in order.
\begin{enumerate}
  \item \emph{General-purpose types} (``general-purpose'', no type, and generic names such as ``claude'' or
  ``default''): the short description and the opening of the task decide. A task that opens with a verb of finding out (search, find, locate, look, explore, investigate, research, read, review, analyze, understand, map, survey, identify, check, inspect, audit, summarize, list, scan, examine, study, trace, gather, collect, compare, evaluate, assess, verify, explain, determine, figure out, report) is a search hand-off, unless the first 40 characters of its description name a review, check, audit, verification or evaluation, in which case it is a review hand-off. A task that
  opens with a verb of making (implement, fix, write, create, add, build, update, edit, modify, refactor, migrate, rename, remove, delete, port, convert, generate, apply, make, change, replace, move, set up, install, run, execute, deploy, commit, draft, rewrite, integrate, wire) is a build hand-off. Other tasks are general.
  \item \emph{Named types}: a type whose name contains review, critic, verify, check, audit, qa, test analysis, silent failure, judge, evaluate, validate, inspector, lint or security is a review hand-off. A name that contains explore, search, research, locate, analyze, investigate, scout, find, map, guide, context, discover, inspect, read, survey, recon, librarian, docs, lookup, understand, planner or architect, or that is exactly plan, is a search hand-off (the built-in exploration and planning types fall here). A name that contains execute,
  build, implement, dev, craft, engineer, coder, fix, worker, writer, refactor, migrate, generator,
  frontend, backend, developer, programmer, tester, test writer or debug is a build hand-off. Others are general.
\end{enumerate}
Examples of descriptions classed as search: ``Research Vercel API deploy static'', ``Summarize PR 1208
diff'', ``Investigate provider access semantics + git''. As build: ``Implement Task 8: Auth handler +
cleanup'', ``Add mid-turn + metadata tests''. As review: ``Review Task 5 (spec + quality)'', ``Audit
reputation DB state''.

\paragraph{Phrase outcome.} The phrase outcome is one when the first 300 characters of the next prompt
contain, case-insensitively, one of: ``still'' followed by not, doesn't, broken, fail, getting, seeing, the
same, happening or showing; ``doesn't/does not/didn't/isn't/won't/not work''; broken; fail, fails, failed,
failing; error; exception; traceback; crash; ``same issue/problem/error/result/thing''; ``no change'';
``nothing changed/happens/happened''; wrong; bug, buggy; regress; undefined; cannot; ``can't find/see/open/load
/run''; panic. The list flags pasted error output as well as complaints, and it also flags some new requests
that mention an error, which makes it a noisy but label-free measure.

\section{Sample Flow, Follow-up and the Label Audit}\label{app:flow}

\paragraph{Sample flow.} The Claude Code sessions contain \FlowRaw episodes, \FlowAll once replayed prompts are set aside. Of these, \FlowTool contain at least
one tool result. \FlowNextAny of those are followed by another human prompt in the same session.
\FlowNoLabel of those prompts carry no label, and \FlowBack carry one but are stamped no later than the episode's own prompt: they open a block of earlier prompts that the log replays inside the session and are not a response to the episode. The remaining \FlowNext episodes have a labeled response, and \FlowDev of them have an
identified developer and form the main sample. Among working episodes with an identified developer, \FollowDeleg\% of
delegated and \FollowSolo\% of solo episodes are followed by a labeled prompt. With the controls of \cref{eq:main},
delegation lowers this share by \FollowBAbs points (s.e.\ \FollowSE). An episode without a follow-up may end a session
because the work was done, because the developer gave up, or because logging stopped.

\paragraph{Bounds.} Lee bounds \citep{lee2009training} assume that delegation can only remove a follow-up that would otherwise have occurred (monotone selection). Here they also require that the delegated and solo episodes with an observed follow-up be otherwise comparable, which the agent's own choice to delegate does not guarantee, so both ranges are scenarios. They trim the better-observed group, here the solo episodes, by the
share of its observations in excess of the other group's rate, once assuming the trimmed episodes were all failures
and once assuming none were. With the raw difference in follow-up rates (\LeeTrimRaw\% of the solo episodes
trimmed), the raw gap of \LeeRaw points lies between \LeeLoRaw and \LeeHiRaw points. As a scenario, trimming by the
adjusted difference (\LeeTrim\%) gives \LeeLo to \LeeHi points; this applies a regression-adjusted share to raw means
and is not a formal bound. Neither range is a sampling confidence interval, and monotone selection cannot be checked
from average follow-up rates.

\paragraph{Codebook and coding.} For each item the coder saw the end of the agent's last reply before the developer
wrote again, with words that reveal delegation (agent, subagent, explore, spawn, delegate, dispatch, worker, scout
and similar) masked, and the developer's next message, and answered four questions. (1) Does the message say or show
that the previous work failed, does not work, produced an error, or is wrong (including a pasted error presented as
a problem with the work, or a factual mistake in what the assistant did)? (2) Does it accept the previous work and
move on without asking to change it? (3) Does it ask to change, extend or redirect the work for reasons other than
failure? (4) Does it concern the same request? Each answer is yes, no or unclear; more than one of (1) to (3) can
be yes. Items were shuffled and identified only by an id. The sample was drawn with 40 episodes in each cell; items whose episode is not in the main sample, or whose pairing with the episode could not be confirmed, are set aside, which leaves \AuditN. The first coding covered all \AuditN items in two halves;
the second coding covered \AuditRelN randomly drawn items without access to the first. On the failure question the
two codings agree on \AuditRelAgreeFailed\% of items (Cohen's $\kappa$ \AuditRelKappaFailed; \AuditRelKappaBinFailed
for yes against not yes). In the main estimates, ``unclear'' counts as not reporting a failure (\AuditUnclear\% of
items); treating it as a failure gives an implied gap of \AuditImpliedGapYes points and dropping those items gives
\AuditImpliedGapDrop. Most messages labeled as no pushback (\AuditSameNon\%) and most corrections
(\AuditSameCorrect\%) still concern the same request, so ``moving on'' usually means accepting a step within a
continuing task.

\paragraph{Label audit.} \Cref{tab:audit} reports the audit codes by the dataset's label and by delegation.

\begin{table}[h]
  \centering
  \caption{Audit of the outcome labels: share of hand-backs coded as followed by a reported failure and
  as accepted, by the dataset's label of the next prompt and by whether the episode was delegated (about 40 items for each label and delegation status, \AuditN in all). The last two rows give the failure rate implied by the audit codes, reweighted to the population of each group, and the failure rate by the dataset's labels.}
  \label{tab:audit}
  \small
  \begin{tabular}{lcccc}
    \toprule
     & \multicolumn{2}{c}{Coded as reporting a failure (\%)} & \multicolumn{2}{c}{Coded as accepting (\%)} \\
    Label of the next prompt & Solo & Delegated & Solo & Delegated \\
    \midrule
    Failure report & \AuditFailSoloFailed & \AuditFailDelegFailed & \AuditFailSoloAccepted & \AuditFailDelegAccepted \\
    Rejection & \AuditRejectSoloFailed & \AuditRejectDelegFailed & \AuditRejectSoloAccepted & \AuditRejectDelegAccepted \\
    Correction & \AuditCorrectSoloFailed & \AuditCorrectDelegFailed & \AuditCorrectSoloAccepted & \AuditCorrectDelegAccepted \\
    No pushback & \AuditNonSoloFailed & \AuditNonDelegFailed & \AuditNonSoloAccepted & \AuditNonDelegAccepted \\
    \midrule
    Implied failure rate (\%) & \AuditImpliedSolo & \AuditImpliedDeleg & & \\
    Labeled failure rate (\%) & \AuditLabelSolo & \AuditLabelDeleg & & \\
    \bottomrule
  \end{tabular}
\end{table}

\end{document}